\documentclass[preprint,12pt]{elsarticle}

\usepackage{amssymb}
\usepackage{amsmath}
\usepackage{subcaption}
\usepackage{tabularray}
\usepackage{caption}
\usepackage{float}

\usepackage{lineno}
\usepackage[hidelinks]{hyperref}
\biboptions{sort&compress}

\journal{Computer Methods in Applied Mechanics and Engineering}
\date{}

\usepackage{booktabs}
\usepackage{tabularx} 
\newcolumntype{L}{>{\raggedright\arraybackslash}X}

\newsavebox{\fitlinebox}
\newcommand{\fitline}[1]{%
  \sbox{\fitlinebox}{#1}%
  \ifdim\wd\fitlinebox>\linewidth
    \resizebox{\linewidth}{!}{\usebox{\fitlinebox}}%
  \else
    \usebox{\fitlinebox}%
  \fi}
\newcommand{\printfig}[1]{\fitline{\includegraphics{#1}}}
\newcommand{\panel}[2]{%
  \begin{tabular}[b]{@{}c@{}}\includegraphics{#1}\\[1mm] \small(#2)\end{tabular}}

\newcommand{\tablefont}{\fontsize{8}{10}\selectfont\renewcommand{\arraystretch}{1.4}}
\newcommand{\cell}[2][1.15]{{\renewcommand{\arraystretch}{#1}\begin{tabular}[t]{@{}l@{}}#2\end{tabular}}}

\makeatletter
\newcommand{\bstctlcite}[1]{\@bsphack
  \if@filesw\immediate\write\@auxout{\string\citation{#1}}\fi
  \@esphack}
\makeatother

\usepackage{etoolbox}
\makeatletter
\patchcmd{\pprintMaketitle}{\elsaddress\par\vskip36pt}{\elsaddress\par\vskip6pt}{}{}
\makeatother

\usepackage{placeins}

\begin{document}
\bstctlcite{BSTcontrol}

\begin{frontmatter}



\title{Accelerated Modeling of Elastic Lattice Structures using Discontinuous Galerkin Domain Decomposition Reduced Order Models} 

\author[princeton]{Axel Larsson}
\author[llnl]{Seung Whan Chung}
\author[llnl]{Youngsoo Choi}
\author[princeton]{Sigrid Adriaenssens}

\affiliation[princeton]{organization={Department of Civil and Environmental Engineering, Princeton University},
            addressline={59 Olden Street},
            city={Princeton},
            postcode={08544},
            state={NJ},
            country={USA}}

\affiliation[llnl]{organization={Center for Applied Scientific Computing, Lawrence Livermore National Laboratory},
            addressline={7000 East Avenue},
            city={Livermore},
            postcode={94550},
            state={CA},
            country={USA}}

\begin{abstract}
Elastic lattice structures are ubiquitous in the built environment and in mechanical metamaterials.
Their global behavior derives from the component design along with the component connectivity at a system level. Simulating this rich behavior at large scales with Finite Element (FE) analysis can be computationally demanding. This work aims to accelerate the large-scale simulation of elastic lattice structures, while minimizing the cost of offline data generation. To this end, the Discontinuous Galerkin Domain Decomposition Reduced Order Model (DGDD-ROM) methodology is extended to elasticity simulations for materials with linear elastic and neo-Hookean hyperelastic behavior, and for the first time in three dimensions. Four example problems demonstrate the method. For each problem, the study evaluates the tradeoff between speedup and accuracy, along with the ability to generalize to unseen boundary conditions and lattice configurations. The code is released as part of the open-source library scaleupROM. The results show, for every problem studied, orders of magnitude speedup at 1\% relative displacement error. The ROM furthermore generalizes to unseen boundary conditions and system level topology. These results show that the DGDD-ROM method gives large speedups over the full-order FE model, while significantly amortizing the cost of data generation and training. The work further enables the design of efficient lattice structures that harness the large scale mechanical behavior of component assemblies.

\end{abstract}


\end{frontmatter}


\section{Introduction}\label{sec:intro} Lattice-type structures are assemblies of regularly repeating connected structural elements. They are frequently found in the built environment and have been employed to construct lightweight facades \cite{RICHARDSON201380}, roof structures \cite{adriaenssens2012shell}, or freestanding towers \cite{beckh2015hyperbolic}. The main advantage of lattice structures is that they combine a low weight with few unique parts \cite{mcbane2021component}, making them suitable for off-site mass production. Lattice structures are also found in the field of mechanical metamaterials \cite{bertoldi2017flexible, deoliveira2023kirigami}, where novel technologies such as additive manufacturing has enabled their use in diverse commercial applications such as 3D-printed shoe soles \cite{zolfagharian2021shoe} and custom orthopedics \cite{wang2016porous, sutradhar2016craniofacial}. The combination of 3D printing and lattice structures has the potential to transform the design and manufacturing of structural systems across scales. 

To design efficient lattice structures, high-fidelity simulations are needed, tying the local component behavior to the global scale \cite{mcbane2021component, mcbane2022stress}. A structure frequently fails at interfaces between components, where a local geometric feature can cause stress concentrations that lead to a global failure. Large scale structures must additionally satisfy building codes, requiring one design to withstand multiple loading combinations. Building codes, such as the Eurocodes, combine permanent, imposed, snow and wind actions into load combinations and define criteria for safe design of steel structures \cite{en1990, en1991-1-1, en1991-1-3, en1991-1-4, en1993-1-1}. When a large number of designs need to be verified against numerous loading combinations for a high-fidelity detailed simulation, the computational cost becomes very high for standard methods such as Finite Element (FE) modeling, especially in the presence of material or geometric nonlinearities \cite{choi2020gradient, larsson2026hyper}. 

Recent years have seen an increased interest in using data-driven methods for speeding up physics calculations \cite{brunton2019datadriven,karniadakis2021piml}. One common approach is Reduced Order Modeling (ROM) where a model that accurately matches the full-order model (FOM), but which is significantly faster to evaluate, is constructed using snapshots of FOM data \cite{benner2015survey,hesthaven2016certified}. ROM methods fall into two classes: Non-intrusive methods assumes no prior knowledge of the governing differential equations, whereas intrusive ROM methods, use the governing equations along with a data-driven part to formulate the ROM itself \cite{peherstorfer2016opinf,hesthaven2018podnn}. Each class has its own advantages and drawbacks.
For instance, non-intrusive ROM methods are typically more flexible and easier to apply when the physics of a system is not known or intractable. Intrusive ROM methods generally extrapolate better and are more interpretable \cite{czech2022crash,rai2026intrusive,choi2025ddfem}. The data-driven finite element method (DD-FEM) proposed by Choi et al. \cite{choi2025ddfem} is an intrusive approach built for reuse at scale. DD-FEM replaces the polynomial basis functions of classical FEM with basis functions learned on small local domains. It then assembles them into a global system the same way finite elements are assembled. A basis is trained once and reused on new loads, boundary conditions, and larger domains, and the formulation keeps the variational structure of FEM. The component ROM in this work can be regarded as an instance of DD-FEM. Each reference component carries a reduced basis trained on small domains. The global ROM is assembled from precomputed component and port blocks through a discontinuous Galerkin domain decomposition (DG-DD) \cite{chung2024trainsmall}.

One prominent subclass of intrusive ROM methods is the projection-based ROM (pROM). In a pROM formulation, the discretized FOM is projected onto a low-dimensional subspace spanned by a reduced basis $\Phi \in \mathbb{R}^{N \times r}$ where $N$ is the number of FOM degrees of freedom. The problem is then solved in terms of the projected degrees of freedom. It is desirable to select $r$ such that $r \ll N$ which leads to a large computational speedup, while still keeping $r$ large enough to maintain sufficient solution accuracy \cite{benner2015survey, hesthaven2016certified}. Proper Orthogonal Decomposition (POD) is a commonly applied method to compute $\Phi$ from snapshots of FOM solutions. The leading $r$ left singular vectors of the snapshot matrix span the $r$-dimensional subspace that best approximates the snapshots in the least-squares sense \cite{berkooz1993pod}. 
For nonlinear problems, projection alone does not remove the dependence on
$N$, since nonlinear terms are evaluated on the FOM mesh. In such cases hyper-reduction methods can be employed to approximate the nonlinear operator at a low computational cost \cite{larsson2026hyper}. pROMs have previously been applied to compressible and turbulent flow
\cite{carlberg2011gnat, carlberg2013gnat, carlberg2018conservative}, Lagrangian hydrodynamics \cite{copeland2022lagrangian}, particle transport \cite{choi2021boltzmann}, and nonlinear dynamical systems \cite{choi2019stlspg}. In solid mechanics, pROMs have reduced models of structural dynamics \cite{amsallem2009manifold} and nonlinear elasticity \cite{kerfriden2011bridging, radermacher2016pod}, and have accelerated structural design optimization \cite{amsallem2015design, choi2020gradient}.
These pROMs are trained on FOM snapshots which have a relatively high computational cost. When the ROM is evaluated only a few times, this offline cost can make the approach less useful despite the online computational speedup \cite{chung2024trainsmall}.

A Component-Wise Reduced Order Model (CWROM) avoids expensive offline FOM sampling by instead doing the sampling and ROM construction at the level of components or small component assemblies. The component ROMs are then assembled to a larger ROM which has the same global topology as the FOM. McBane et al. applied CWROMs to lattice structures in linear elasticity for topology optimization \cite{mcbane2021component, mcbane2022stress}. Their formulation follows the static condensation reduced basis element (SCRBE) method \cite{huynh2013scrbe, huynh2013scrbecomplex}. SCRBE couples components through their shared interface (port) degrees of freedom, which are retained after static condensation as in component mode synthesis (CMS)
\cite{hurty1965cms, craig1968coupling}, and approximates each component
interior with a reduced basis. Port reduction further compresses the interface spaces \cite{eftang2013port}. Chung et al. \cite{chung2024trainsmall} introduced a CWROM based on POD of a
discontinuous Galerkin domain decomposition (DG-DD) FE model, in which components couple through interior-penalty terms on the interfaces rather than through shared interface degrees of freedom. The method was demonstrated on the Poisson, Stokes and steady advection-diffusion equations in two dimensions, and later extended to the steady Navier-Stokes equations \cite{chung2024navierstokes}. 

The DGDD-ROM method has not previously been applied to elasticity. This paper extends it to lattice structures with linear elastic and hyperelastic (neo-Hookean) mechanical behavior, in two and three dimensions. The method is verified on four numerical examples:
\begin{enumerate}
  \item 2D, linear elastic, cantilever lattice, clamped left edge and
  prescribed vertical displacement on the right edge, 1.22 million degrees of freedom.
  \item 2D, linear elastic, frame tower, clamped base and lateral wind traction,
  7.63 million degrees of freedom.
  \item 3D, linear elastic, octet-truss cube and beams, clamped base and
  prescribed vertical displacement on top (cube) or clamped end supports and
  mid-span vertical traction (beams), up to 5.23 million degrees of freedom.
  \item 3D, neo-Hookean, octet-truss cube, clamped base and prescribed vertical
  compression on top, up to 4.42 million degrees of freedom.
\end{enumerate}

The rest of the paper is organized as follows:
Section~\ref{sec:theory} presents the theory, and Section~\ref{sec:methods}
describes the methods. Section~\ref{sec:results} reports the results of the
numerical experiments. Section~\ref{sec:discussion-conclusion} discusses the experimental findings, and draws conclusions for future research directions.

\section{Theory}\label{sec:theory}
This section introduces the theoretical foundations of the proposed method. First, a brief account of linear elasticity and neo-Hookean elasticity is presented in a discontinuous Galerkin formulation, followed by the DGDD-ROM formulation as originally introduced in \cite{chung2024trainsmall}. Finally the extension of DGDD-ROM to elasticity is presented.

\subsection{Linear elasticity governing equations}
Consider a static, deformable body with isotropic linear elastic material with domain $\Omega \subset \mathbb{R}^{\rm{d}}$ for $\rm{d} = 2,3$. The boundary $\partial\Omega$ is split into two disjoint sets: $\partial\Omega_{\rm{di}}$ with prescribed displacements, and $\partial\Omega_{\rm{ne}}$ with prescribed traction. The strong form of the equilibrium equation is written \cite{gosz2017fem}:
\begin{equation}
\begin{aligned}
-\nabla \cdot \boldsymbol{\sigma}(\mathbf{u}) &= \mathbf{f} && \text{in } \Omega, \\
\mathbf{u} &= \mathbf{g}_{\mathrm{di}} && \text{on } \partial\Omega_{\mathrm{di}}, \\
\boldsymbol{\sigma}(\mathbf{u})\,\mathbf{n} &= \mathbf{g}_{\mathrm{ne}} && \text{on } \partial\Omega_{\mathrm{ne}},
\end{aligned}
\label{eq:elasticity}
\end{equation}
where $\mathbf{u}$ are the displacements, $\boldsymbol{\sigma}$ is the Cauchy stress tensor, $\mathbf{f}$ is a body force acting on the domain, $\mathbf{g}_{\mathrm{ne}}$ is a prescribed traction on $\partial\Omega_{\rm{ne}}$, $\mathbf{n} $ is the boundary normal and $\mathbf{g}_{\mathrm{di}}$ are prescribed displacements on $\partial\Omega_{\rm{di}}$. The stress tensor $\boldsymbol{\sigma}$ is defined using the Lamé material parameters $\lambda$ and $\mu$ and the strain tensor $\boldsymbol{\varepsilon}(\mathbf{u})$ as:
\begin{equation}
\boldsymbol{\sigma}(\mathbf{u}) = \lambda \operatorname{tr}\bigl(\boldsymbol{\varepsilon}(\mathbf{u})\bigr)\,\mathbf{I} + 2\mu\,\boldsymbol{\varepsilon}(\mathbf{u}),
\qquad
\boldsymbol{\varepsilon}(\mathbf{u}) = \tfrac{1}{2}\bigl(\nabla\mathbf{u} + \nabla\mathbf{u}^{\top}\bigr).
\label{eq:hooke}
\end{equation}

\subsection{DG decomposition of linear elasticity equations}
Following \cite{chung2024trainsmall}, $\Omega$ is subdivided into $M$ disjoint subdomains, where every subdomain $\Omega_m$ is a translated duplicate of a reference domain ${\bar\Omega}_r \in \mathbb{C}$, associated with an index function $r(m)$, writing $\mathbf{u}_m$ as the restriction of $\mathbf{u}$ onto $\Omega_m$:
\begin{equation}
\Omega = \bigcup_{m=1}^{M} \Omega_m,
\qquad
\Omega_m \cap \Omega_n = \emptyset \;\; (m \neq n),
\qquad
\overline{\Omega}_{r(m)} \in \mathbb{C} = \{\overline{\Omega}_1, \overline{\Omega}_2, \dots\},
\label{eq:decomposition}
\end{equation}
where $\mathbf{n}$ the outward normal of $\Omega_m$ and the port between subdomain $m$ and $n$ as $\Gamma_{m,n}$. The solution to the linear elasticity governing equation satisfies the following equilibrium and continuity conditions:
\begin{equation}
\begin{aligned}
-\nabla \cdot \boldsymbol{\sigma}(\mathbf{u}_m) &= \mathbf{f} && \text{in } \Omega_m, \\
[\![\mathbf{u}]\!] = \mathbf{u}_m - \mathbf{u}_n &= \mathbf{0} && \text{on } \Gamma_{m,n}, \\
[\![\boldsymbol{\sigma}(\mathbf{u})\,\mathbf{n}]\!] = \bigl(\boldsymbol{\sigma}(\mathbf{u}_m) - \boldsymbol{\sigma}(\mathbf{u}_n)\bigr)\,\mathbf{n} &= \mathbf{0} && \text{on } \Gamma_{m,n}.
\end{aligned}
\label{eq:interface}
\end{equation}

Analogous to \cite{chung2024trainsmall}, a discontinuous Galerkin approximation of the solution is introduced, where the piecewise polynomial finite element space $\mathbb{Q}_k$ of order $k$ is defined in the following manner:
\begin{equation}
\begin{aligned}
\mathbb{Q}_k &= \prod_{m=1}^{M} \mathbb{Q}_{m,k}, \\
\mathbb{Q}_{m,k} &= \bigl\{ \mathbf{u} \in L^2(\Omega_m)^d \;:\; \mathbf{u}|_{T} \in V_k(T)^d \;\; \forall T \in \mathcal{T}(\Omega_m) \bigr\},
\end{aligned}
\label{eq:dgspace}
\end{equation}
where $T$ denotes an element, $\mathbf{u}|_{T}$ denotes the restriction of $\mathbf{u}$ onto an element, $\mathcal{T}(\Omega_m) $ is the set of elements in $\Omega_m$ (its mesh) and $V_k(T)^d$  is the element-wise polynomial function space, of order $k$ and vector component count $d$. The solution is thus continuous within elements and can be discontinuous between elements. The approximation above is used to seek the solution $\mathbf{u} \in\mathbb{Q}_k$ to the weak form of the elasticity problem. This problem can be written as:
\begin{equation}
B\langle \mathbf{u}^\dagger, \mathbf{u} \rangle = L\langle \mathbf{u}^\dagger, \mathbf{f} \rangle
\qquad \forall\, \mathbf{u}^\dagger \in \mathbb{Q}_k,
\label{eq:weakform}
\end{equation}
where $\mathbf{u}^\dagger$ is the test function, chosen from the same space as the trial functions. $B$ is a bilinear form and $L$ is a linear form. In the case of linear elasticity, the bilinear form is defined as \cite{hansbo2003dgelasticity,arnold1982interior,anderson2021mfem}:
\begin{equation}
\begin{aligned}
B\langle \mathbf{u}^\dagger, \mathbf{u} \rangle
={}& \sum_{T \in \mathcal{T}(\Omega)} \langle \boldsymbol{\sigma}(\mathbf{u}), \boldsymbol{\varepsilon}(\mathbf{u}^\dagger) \rangle_T
  + \sum_{F \in \mathcal{F} \cup \mathcal{F}_{\mathrm{di}}} \Bigl(
  - \langle \{\!\!\{ \boldsymbol{\sigma}(\mathbf{u})\,\mathbf{n} \}\!\!\}, [\![ \mathbf{u}^\dagger ]\!] \rangle_F \\
& + \alpha \, \langle [\![ \mathbf{u} ]\!], \{\!\!\{ \boldsymbol{\sigma}(\mathbf{u}^\dagger)\,\mathbf{n} \}\!\!\} \rangle_F
  + \gamma \, \langle \{\!\!\{ \beta \, \Delta x^{-1} \}\!\!\} \, [\![ \mathbf{u} ]\!], [\![ \mathbf{u}^\dagger ]\!] \rangle_F \Bigr),
\end{aligned}
\label{eq:Bglobal}
\end{equation}
where $\langle \cdot, \cdot \rangle_X$ denotes the $L^2$ inner product on the set $X$. For vectors this is $\langle \mathbf{v}, \mathbf{w} \rangle_X = \int_X \mathbf{v} \cdot \mathbf{w} \,\mathrm{d}x$, and for tensors this is $\langle \boldsymbol{\sigma}, \boldsymbol{\varepsilon} \rangle_X = \int_X \boldsymbol{\sigma} : \boldsymbol{\varepsilon} \,\mathrm{d}x$. The elements are denoted $T $ and the full mesh $\mathcal{T} (\Omega) =  \bigcup_{m=1}^{M} \mathcal{T}(\Omega_m)$, while the element faces are denoted $F$, with $\mathcal{F}$ being the set of interior element faces and  $\mathcal{F}_{\mathrm{di}}$ is the set of boundary element faces with prescribed displacements. The jump operator at a face is denoted $[\![ \cdot ]\!]$ and the average is denoted $\{\!\!\{ \cdot \}\!\!\}$ \cite{hansbo2003dgelasticity}. The constant $\alpha$ is set to $\alpha = -1$ to ensure that the bilinear form is symmetric (symmetric interior penalty Galerkin) \cite{riviere2008dg}. The last term in the equation above is a stabilizing term  scaled by $\gamma>0$,  set to $\gamma = (k+1)^2$  \cite{anderson2021mfem,chung2024trainsmall}. The material constant is $\beta = \lambda + 2\mu$ \cite{hansbo2003dgelasticity}.  The local mesh size: $\Delta x = |T|/|F|$ where $|T|$ is the element volume and $|F|$ is the face area (or element area and face length in 2D, respectively) \cite{anderson2021mfem}. The linear form $L$ is expanded in a similar way as the bilinear form:
\begin{equation}
\begin{aligned}
L\langle \mathbf{u}^\dagger, \mathbf{f} \rangle
={}& \langle \mathbf{f}, \mathbf{u}^\dagger \rangle_{\Omega}
 + \langle \mathbf{g}_{\mathrm{ne}}, \mathbf{u}^\dagger \rangle_{\partial\Omega_{\mathrm{ne}}} \\
& + \sum_{F \in \mathcal{F}_{\mathrm{di}}} \Bigl(
   \alpha \, \langle \mathbf{g}_{\mathrm{di}}, \boldsymbol{\sigma}(\mathbf{u}^\dagger)\,\mathbf{n} \rangle_F
 + \gamma \, \langle \beta \, \Delta x^{-1} \, \mathbf{g}_{\mathrm{di}}, \mathbf{u}^\dagger \rangle_F \Bigr).
\end{aligned}
\label{eq:Lglobal}
\end{equation}
Following \cite{chung2024trainsmall}, the bilinear and linear forms are split into:
\begin{equation}
\begin{aligned}
B\langle \mathbf{u}^\dagger, \mathbf{u} \rangle &= \sum_{m=1}^{M} B_m\langle \mathbf{u}^\dagger, \mathbf{u} \rangle
  + \sum_{(m,n) \in \mathbb{I}} B_{m,n}\langle \mathbf{u}^\dagger, \mathbf{u} \rangle
  + \sum_{m=1}^{M} B_{m,\mathrm{di}}\langle \mathbf{u}^\dagger, \mathbf{u} \rangle, \\
L\langle \mathbf{u}^\dagger, \mathbf{f} \rangle &= \sum_{m=1}^{M} L_m\langle \mathbf{u}^\dagger, \mathbf{f} \rangle
  + L_{\mathrm{ne}}\langle \mathbf{u}^\dagger, \mathbf{f} \rangle
  + L_{\mathrm{di}}\langle \mathbf{u}^\dagger, \mathbf{f} \rangle,
\end{aligned}
\label{eq:split}
\end{equation}
where $\mathbb{I} = \{(m,n) : \Gamma_{m,n} \neq \emptyset,\ m < n\}$, and the individual contributions are:
\begin{equation}
\begin{aligned}
B_m\langle \mathbf{u}^\dagger, \mathbf{u} \rangle &= \sum_{T \in \mathcal{T}(\Omega_m)} \langle \boldsymbol{\sigma}(\mathbf{u}), \boldsymbol{\varepsilon}(\mathbf{u}^\dagger) \rangle_T + \sum_{F \in \mathcal{F}_m} B_F\langle \mathbf{u}^\dagger, \mathbf{u} \rangle, \\
B_{m,n}\langle \mathbf{u}^\dagger, \mathbf{u} \rangle &= \sum_{F \subset \Gamma_{m,n}} B_F\langle \mathbf{u}^\dagger, \mathbf{u} \rangle, \\
B_{m,\mathrm{di}}\langle \mathbf{u}^\dagger, \mathbf{u} \rangle &= \sum_{F \subset \Gamma_{m,\mathrm{di}}} B_F\langle \mathbf{u}^\dagger, \mathbf{u} \rangle, \\[6pt]
L_m\langle \mathbf{u}^\dagger, \mathbf{f} \rangle &= \langle \mathbf{f}, \mathbf{u}^\dagger \rangle_{\Omega_m}, \\
L_{\mathrm{ne}}\langle \mathbf{u}^\dagger, \mathbf{f} \rangle &= \langle \mathbf{g}_{\mathrm{ne}}, \mathbf{u}^\dagger \rangle_{\partial\Omega_{\mathrm{ne}}}, \\
L_{\mathrm{di}}\langle \mathbf{u}^\dagger, \mathbf{f} \rangle &= \sum_{F \in \mathcal{F}_{\mathrm{di}}} \Bigl(
   \alpha \, \langle \mathbf{g}_{\mathrm{di}}, \boldsymbol{\sigma}(\mathbf{u}^\dagger)\,\mathbf{n} \rangle_F
 + \gamma \, \langle \beta \, \Delta x^{-1} \, \mathbf{g}_{\mathrm{di}}, \mathbf{u}^\dagger \rangle_F \Bigr),
\end{aligned}
\label{eq:split_comp}
\end{equation}
with $\mathcal{F}_m$  denoting the set of interior faces and $\Gamma_{m,\mathrm{di}} = \partial \Omega_m \cap  \partial \Omega_{\mathrm{di}}$. The above bilinear form contributions can be written with matrices:
\begin{equation}
\begin{aligned}
B_m\langle \mathbf{u}^\dagger, \mathbf{u} \rangle &= \mathbf{u}_m^{\dagger\top} \mathbf{B}_m \mathbf{u}_m,
\qquad
B_{m,\mathrm{di}}\langle \mathbf{u}^\dagger, \mathbf{u} \rangle = \mathbf{u}_m^{\dagger\top} \mathbf{B}_{m,\mathrm{di}} \mathbf{u}_m, \\
B_{m,n}\langle \mathbf{u}^\dagger, \mathbf{u} \rangle &=
\begin{pmatrix} \mathbf{u}_m^{\dagger} \\ \mathbf{u}_n^{\dagger} \end{pmatrix}^{\!\top}
\begin{pmatrix} \mathbf{B}_{mm} & \mathbf{B}_{mn} \\ \mathbf{B}_{nm} & \mathbf{B}_{nn} \end{pmatrix}
\begin{pmatrix} \mathbf{u}_m \\ \mathbf{u}_n \end{pmatrix}.
\end{aligned}
\label{eq:matrixB}
\end{equation}
Here $N_m = \dim \mathbb{Q}_{m,k}$ is the number of degrees of freedom on $\Omega_m$. The global number of degrees of freedom is $N = \sum_{m=1}^{M} N_m$. $\mathbf{u}_m, \mathbf{u}_m^{\dagger} \in \mathbb{R}^{N_m}$ denote the coefficient vectors of the global solution and test function on $\Omega_m$. The global solution vector is obtained by assembling coefficient vectors: $\mathbf{u} = (\mathbf{u}_1^{\top}, \dots, \mathbf{u}_M^{\top})^{\top} \in \mathbb{R}^{N}$ and the global test function vector $\mathbf{u}^{\dagger}\in \mathbb{R}^{N}$ is assembled the same way. The bilinear contribution matrices are $\mathbf{B}_m, \mathbf{B}_{m,\mathrm{di}} \in \mathbb{R}^{N_m \times N_m}$ and, for each interface pair $(m,n) \in \mathbb{I}$, $\mathbf{B}_{ij} \in \mathbb{R}^{N_i \times N_j}$ with $i, j \in \{m, n\}$. Similarly to the bilinear form, the linear form can be written with vector dot products as:
\begin{equation}
L_m\langle \mathbf{u}^\dagger, \mathbf{f} \rangle = \mathbf{u}_m^{\dagger\top} \mathbf{L}_m,
\qquad
L_{\mathrm{ne}}\langle \mathbf{u}^\dagger, \mathbf{f} \rangle = \mathbf{u}^{\dagger\top} \mathbf{L}_{\mathrm{ne}},
\qquad
L_{\mathrm{di}}\langle \mathbf{u}^\dagger, \mathbf{f} \rangle = \mathbf{u}^{\dagger\top} \mathbf{L}_{\mathrm{di}},
\label{eq:matrixL}
\end{equation}
with $\mathbf{L}_m \in \mathbb{R}^{N_m}$ and $\mathbf{L}_{\mathrm{ne}}, \mathbf{L}_{\mathrm{di}} \in \mathbb{R}^{N}$. The global Full Order Model (FOM) system is assembled from the bilinear and linear form contributions \cite{anderson2021mfem, chung2024trainsmall}:
\begin{equation}
\mathbf{B}\,\mathbf{u} = \mathbf{L},
\qquad \mathbf{B} \in \mathbb{R}^{N \times N}, \quad \mathbf{u},\, \mathbf{L} \in \mathbb{R}^{N}.
\label{eq:fomsystem}
\end{equation}

\subsection{Component-wise reduced order model}
The degrees of freedom of a reference domain $\mathbf{u}_r\in \mathbb{R}^{N_r}$ can be approximated utilizing a reduced basis $\boldsymbol{\Phi}_r = \begin{pmatrix} {}_{1}\boldsymbol{\phi}_r & \cdots & {}_{R_r}\boldsymbol{\phi}_r \end{pmatrix} \in \mathbb{R}^{N_r \times R_r}$ with $R_r$ being the reduced dimension and ${}_{i}\boldsymbol{\phi}_r$ denoting the $i$-th basis vector \cite{chung2024trainsmall}. The reduced basis can be found by computing the Singular Value Decomposition (SVD) of a FOM result snapshot matrix $\mathbf{Q}_r = \begin{pmatrix} {}_{1}\mathbf{u}_r & {}_{2}\mathbf{u}_r & \cdots & {}_{S_r}\mathbf{u}_r \end{pmatrix} \in \mathbb{R}^{N_r \times S_r}$, where $\mathbf{u}_r$ is a block of $\mathbf{u}_m$ from a reference subdomain with $r(m) = r$ and $S_r$ is the number of snapshots. The snapshot matrix $\mathbf{Q}_r$ is decomposed with a thin SVD as:
\begin{equation}
\begin{aligned}
\mathbf{Q}_r &= \tilde{\boldsymbol{\Phi}}_r \tilde{\mathbf{S}}_r \tilde{\mathbf{V}}_r^{\top},
\qquad
\tilde{\mathbf{S}}_r = \operatorname{diag}\bigl( {}_{1}s_r, {}_{2}s_r, \dots \bigr), \qquad {}_{1}s_r \geq {}_{2}s_r \geq \dots \geq 0,\\
\tilde{\boldsymbol{\Phi}}_r &= \begin{pmatrix} {}_{1}\boldsymbol{\phi}_r & {}_{2}\boldsymbol{\phi}_r & \cdots \end{pmatrix},
\qquad
\tilde{\boldsymbol{\Phi}}_r^{\top} \tilde{\boldsymbol{\Phi}}_r = \tilde{\mathbf{V}}_r^{\top} \tilde{\mathbf{V}}_r = \mathbf{I}.
\end{aligned}
\label{eq:pod}
\end{equation}
The reduced basis $\boldsymbol{\Phi}_r$ is formed by taking the $R_r$ first columns of $\tilde{\boldsymbol{\Phi}}_r$, which are left singular vectors of  $\mathbf{Q}_r$. The solution coefficients of each subdomain are approximated as $\mathbf{u}_m \approx \boldsymbol{\Phi}_{r(m)} \hat{\mathbf{u}}_m$ where the reduced coordinates are denoted $\hat{\mathbf{u}}_m \in \mathbb{R}^{R_{r(m)}}$ \cite{chung2024trainsmall}. The global solution coefficients are approximated by assembling the subdomain approximations:
\begin{equation}
\mathbf{u} \approx \boldsymbol{\Phi} \hat{\mathbf{u}} =
\begin{pmatrix}
\boldsymbol{\Phi}_{r(1)} & & \\
& \ddots & \\
& & \boldsymbol{\Phi}_{r(M)}
\end{pmatrix}
\begin{pmatrix} \hat{\mathbf{u}}_1 \\ \vdots \\ \hat{\mathbf{u}}_M \end{pmatrix},
\qquad
\mathbf{u}^{\dagger} \approx \boldsymbol{\Phi} \hat{\mathbf{u}}^{\dagger}.
\label{eq:globalbasis}
\end{equation}
Here $\boldsymbol{\Phi} \in \mathbb{R}^{N \times R}$  is the global reduced basis, with the global reduced dimension $R = \sum_{m=1}^{M} R_{r(m)}$. The global reduced solution and test function coefficients are denoted $\hat{\mathbf{u}}, \hat{\mathbf{u}}^{\dagger} \in \mathbb{R}^{R}$. The bilinear and linear form on subdomain $m$ is approximated as $B_m\langle \mathbf{u}^\dagger, \mathbf{u} \rangle \approx \hat{\mathbf{u}}_m^{\dagger\top} \hat{\mathbf{B}}_m \hat{\mathbf{u}}_m$ and  $L_m\langle \mathbf{u}^\dagger, \mathbf{f} \rangle \approx \hat{\mathbf{u}}_m^{\dagger\top} \hat{\mathbf{L}}_m$,  respectively. The reduced matrix $\hat{\mathbf{B}}_m$ and vector $\hat{\mathbf{L}}_m$ are found by projection onto the corresponding reduced basis, with the interface and boundary terms reduced in a similar manner \cite{chung2024trainsmall}: 
\begin{equation}
\begin{aligned}
\hat{\mathbf{B}}_m &= \boldsymbol{\Phi}_{r(m)}^{\top} \mathbf{B}_m \boldsymbol{\Phi}_{r(m)},
\qquad
\hat{\mathbf{B}}_{m,\mathrm{di}} = \boldsymbol{\Phi}_{r(m)}^{\top} \mathbf{B}_{m,\mathrm{di}} \boldsymbol{\Phi}_{r(m)}, \\
\hat{\mathbf{B}}_{ij} &= \boldsymbol{\Phi}_{r(i)}^{\top} \mathbf{B}_{ij} \boldsymbol{\Phi}_{r(j)},
\qquad i, j \in \{m, n\},
\end{aligned}
\label{eq:romB}
\end{equation}
\begin{equation}
\hat{\mathbf{L}}_m = \boldsymbol{\Phi}_{r(m)}^{\top} \mathbf{L}_m,
\qquad
\hat{\mathbf{L}}_{\mathrm{ne}} = \boldsymbol{\Phi}^{\top} \mathbf{L}_{\mathrm{ne}},
\qquad
\hat{\mathbf{L}}_{\mathrm{di}} = \boldsymbol{\Phi}^{\top} \mathbf{L}_{\mathrm{di}},
\label{eq:romL}
\end{equation}
where $\hat{\mathbf{B}}_m, \hat{\mathbf{B}}_{m,\mathrm{di}} \in \mathbb{R}^{R_{r(m)} \times R_{r(m)}}$, $\hat{\mathbf{B}}_{ij} \in \mathbb{R}^{R_{r(i)} \times R_{r(j)}}$, $(m,n) \in \mathbb{I}$, and $\hat{\mathbf{L}}_m \in \mathbb{R}^{R_{r(m)}}$, $\hat{\mathbf{L}}_{\mathrm{ne}}, \hat{\mathbf{L}}_{\mathrm{di}} \in \mathbb{R}^{R}$. 
Since each subdomain $m$ is a translated copy of its reference component $r$, their bilinear matrix is the same, $\mathbf{B}_m = \mathbf{B}_{r(m)}$ and $\hat{\mathbf{B}}_r = \boldsymbol{\Phi}_r^{\top} \mathbf{B}_r \boldsymbol{\Phi}_r$. Thus the reduction only needs to be computed on the reference domains, and can be precomputed. This gives a speed up of the ROM construction when the number of subdomains $M$ is large compared to the number of reference components $|\mathbb{C}|$. The interface bilinear forms can be precomputed in a similar manner, by considering a reference port $p(m,n)$, mapped to reference components $(r, r')$. The reference reduced port matrix $\hat{\mathbf{B}}_p \in \mathbb{R}^{(R_r + R_{r'}) \times (R_r + R_{r'})}$ is formed from the reference port matrix $\mathbf{B}_p \in \mathbb{R}^{(N_r + N_{r'}) \times (N_r + N_{r'})}$ by:
\begin{equation}
\begin{aligned}
\begin{pmatrix} \hat{\mathbf{B}}_{mm} & \hat{\mathbf{B}}_{mn} \\ \hat{\mathbf{B}}_{nm} & \hat{\mathbf{B}}_{nn} \end{pmatrix}
&= \hat{\mathbf{B}}_{p(m,n)},
\qquad
\hat{\mathbf{B}}_p =
\begin{pmatrix} \boldsymbol{\Phi}_r & \\ & \boldsymbol{\Phi}_{r'} \end{pmatrix}^{\!\top}
\mathbf{B}_p
\begin{pmatrix} \boldsymbol{\Phi}_r & \\ & \boldsymbol{\Phi}_{r'} \end{pmatrix}.
\end{aligned}
\label{eq:precomp}
\end{equation}
Assembling the subdomain matrices leads to the DGDD-ROM global reduced system: 
\begin{equation}
\hat{\mathbf{B}}\,\hat{\mathbf{u}} = \hat{\mathbf{L}},
\qquad
\hat{\mathbf{B}} = \boldsymbol{\Phi}^{\top} \mathbf{B}\, \boldsymbol{\Phi} \in \mathbb{R}^{R \times R},
\qquad
\hat{\mathbf{L}} = \boldsymbol{\Phi}^{\top} \mathbf{L} \in \mathbb{R}^{R}.
\label{eq:romsystem}
\end{equation}

\subsection{Neo-Hookean extension}
The governing equations for an elastic body with a nonlinear neo-Hookean material law, and geometric nonlinearity are written in the strong form as \cite{noels2006hyperelasticity,anderson2021mfem}:
\begin{equation}
\begin{aligned}
-\nabla \cdot \mathbf{P}(\mathbf{F}) &= \mathbf{f} && \text{in } \Omega, \\
\mathbf{u} &= \mathbf{g}_{\mathrm{di}} && \text{on } \partial\Omega_{\mathrm{di}}, \\
\mathbf{P}(\mathbf{F})\,\mathbf{n} &= \mathbf{g}_{\mathrm{ne}} && \text{on } \partial\Omega_{\mathrm{ne}},
\end{aligned}
\label{eq:hyperstrong}
\end{equation}
where $\mathbf{F} = \mathbf{I} + \nabla \mathbf{u}$  is the deformation gradient, evaluated in the reference configuration. $\mathbf{P}(\mathbf{F})$ is the first Piola-Kirchhoff stress tensor, which is the derivative of $W$, the neo-Hookean strain energy density function, with respect to the deformation gradient:
\begin{equation}
\begin{aligned}
W(\mathbf{F}) & = \frac{\mu}{2} \bigl( J^{-2/d}\, \mathbf{F} : \mathbf{F} - d \bigr) + \frac{K}{2} (J - 1)^2, \\
\mathbf{P}(\mathbf{F}) = \frac{\partial W}{\partial \mathbf{F}}
& = \mu J^{-2/d} \Bigl( \mathbf{F} - \frac{\mathbf{F} : \mathbf{F}}{d}\, \mathbf{F}^{-\top} \Bigr) + K J (J - 1)\, \mathbf{F}^{-\top},
\end{aligned}
\label{eq:neohookean}
\end{equation}
where $J = \det \mathbf{F}$  and $K = \lambda + 2\mu/d$ is the bulk modulus. The DG system for neo-Hookean hyperelasticity is formulated analogous to~\eqref{eq:split_comp}, with $\alpha = 0$, (the incomplete interior penalty Galerkin method, following \cite{dawson2004compatible}), $C$ denoting a general nonlinear form, and the material penalty weight $\beta(\mathbf{F}) = K \max\bigl(1,\, J(2J - 1)\bigr) + 2\mu \max\Bigl(1,\, \frac{|J|^{-2/d}\, \mathbf{F} : \mathbf{F}}{d}\Bigr)$:
\begin{equation}
\begin{aligned}
C_F\langle \mathbf{u}^\dagger, \mathbf{u} \rangle &=
-\langle \{\!\!\{ \mathbf{P}(\mathbf{F})\,\mathbf{n} \}\!\!\}, [\![ \mathbf{u}^\dagger ]\!] \rangle_F
+ \gamma \, \langle \{\!\!\{ \beta(\mathbf{F})\, \Delta x^{-1} \}\!\!\} [\![ \mathbf{u} ]\!], [\![ \mathbf{u}^\dagger ]\!] \rangle_F,\\
C_m\langle \mathbf{u}^\dagger, \mathbf{u} \rangle &= \sum_{T \in \mathcal{T}(\Omega_m)} \langle \mathbf{P}(\mathbf{F}), \nabla \mathbf{u}^\dagger \rangle_T + \sum_{F \in \mathcal{F}_m} C_F\langle \mathbf{u}^\dagger, \mathbf{u} \rangle, \\
C_{m,n}\langle \mathbf{u}^\dagger, \mathbf{u} \rangle &= \sum_{F \subset \Gamma_{m,n}} C_F\langle \mathbf{u}^\dagger, \mathbf{u} \rangle, \\
C_{m,\mathrm{di}}\langle \mathbf{u}^\dagger, \mathbf{u} \rangle &= \sum_{F \subset \Gamma_{m,\mathrm{di}}} \Bigl(
-\langle \mathbf{P}(\mathbf{F})\,\mathbf{n}, \mathbf{u}^\dagger \rangle_F
+ \gamma \, \langle \beta(\mathbf{F})\, \Delta x^{-1} (\mathbf{u} - \mathbf{g}_{\mathrm{di}}), \mathbf{u}^\dagger \rangle_F \Bigr).
\end{aligned}
\label{eq:hyperforms}
\end{equation}
The global nonlinear form follows from the assembly of the subdomain nonlinear forms:
\begin{equation}
\begin{aligned}
C\langle \mathbf{u}^\dagger, \mathbf{u} \rangle &= L\langle \mathbf{u}^\dagger, \mathbf{f} \rangle
\qquad \forall\, \mathbf{u}^\dagger \in \mathbb{Q}_k, \\
C\langle \mathbf{u}^\dagger, \mathbf{u} \rangle &= \sum_{m=1}^{M} C_m\langle \mathbf{u}^\dagger, \mathbf{u} \rangle
  + \sum_{(m,n) \in \mathbb{I}} C_{m,n}\langle \mathbf{u}^\dagger, \mathbf{u} \rangle
  + \sum_{m=1}^{M} C_{m,\mathrm{di}}\langle \mathbf{u}^\dagger, \mathbf{u} \rangle, \\
L\langle \mathbf{u}^\dagger, \mathbf{f} \rangle &= \sum_{m=1}^{M} L_m\langle \mathbf{u}^\dagger, \mathbf{f} \rangle
  + L_{\mathrm{ne}}\langle \mathbf{u}^\dagger, \mathbf{f} \rangle.
\end{aligned}
\label{eq:hyperweak}
\end{equation}
The global solution coefficient vector is approximated as $\mathbf{u}_m \approx \boldsymbol{\Phi}_{r(m)} \hat{\mathbf{u}}_m$, leading to the reduced subdomain nonlinear forms \cite{chung2024navierstokes}:
\begin{equation}
\begin{aligned}
\hat{C}_m\langle \hat{\mathbf{u}}^\dagger, \hat{\mathbf{u}} \rangle &= C_m\langle \boldsymbol{\Phi}_{r(m)}\hat{\mathbf{u}}_m^\dagger, \boldsymbol{\Phi}_{r(m)}\hat{\mathbf{u}}_m \rangle, \\
\hat{C}\langle \hat{\mathbf{u}}^\dagger, \hat{\mathbf{u}} \rangle &= \sum_{m=1}^{M} \hat{C}_m\langle \hat{\mathbf{u}}^\dagger, \hat{\mathbf{u}} \rangle
+ \sum_{(m,n) \in \mathbb{I}} \hat{C}_{m,n}\langle \hat{\mathbf{u}}^\dagger, \hat{\mathbf{u}} \rangle
+ \sum_{m=1}^{M} \hat{C}_{m,\mathrm{di}}\langle \hat{\mathbf{u}}^\dagger, \hat{\mathbf{u}} \rangle, \\
\hat{L}\langle \hat{\mathbf{u}}^\dagger, \mathbf{f} \rangle &= L\langle \boldsymbol{\Phi}\hat{\mathbf{u}}^\dagger, \mathbf{f} \rangle, \\
\end{aligned}
\label{eq:hyperrom}
\end{equation}
yielding the global reduced weak form problem:
\[\hat{C}\langle \hat{\mathbf{u}}^\dagger, \hat{\mathbf{u}} \rangle = \hat{L}\langle \hat{\mathbf{u}}^\dagger, \mathbf{f} \rangle
\qquad \forall\, \hat{\mathbf{u}}^\dagger \in \mathbb{R}^{R}.\]
The above nonlinear forms cannot be precomputed as reduced matrices. Even with a reduced solution vector, evaluating them scales with the FOM size $N$. Instead the nonlinear forms are reduced with the Empirical Quadrature Procedure (EQP) \cite{yano2019eqp} where a vector of quadrature weights $\mathbf{w}$ is computed to approximate the integration:
\begin{equation}
\sum_{T \in \mathcal{T}(\Omega_m)} \langle \mathbf{P}(\mathbf{F}), \nabla \mathbf{u}^\dagger \rangle_T
\approx \sum_{q=1}^{N_q} w_q \, \mathbf{P}\bigl(\mathbf{F}(\mathbf{x}_q)\bigr) : \nabla \mathbf{u}^\dagger(\mathbf{x}_q),
\qquad w_q > 0.
\label{eq:eqp}
\end{equation}
To determine $\mathbf{w}$, we seek to solve the following problem, while minimizing the number of nonzero weights $N_q = \|\mathbf{w}\|_0$:
\begin{equation}
\mathbf{w} \geq \mathbf{0},
\qquad
\bigl| (\mathbf{G}\mathbf{w})_k - b_k \bigr| \leq \varepsilon_{\mathrm{EQP}}\, |b_k| \quad \forall k,
\qquad
\mathbf{b} = \mathbf{G}\bar{\mathbf{w}},
\label{eq:eqptrain}
\end{equation}
where $k(i,s)$ is an index over pairs of basis vectors $i = 1, \dots, R_r$ and snapshots  $s = 1, \dots, S_r$. These pairs identify integrand samples \[
b_k = \sum_{T \in \mathcal{T}(\overline{\Omega}_r)} \langle \mathbf{P}(\mathbf{F}({}_{s}\mathbf{u}_r)), \nabla {}_{i}\boldsymbol{\phi}_r \rangle_T.
\]
The EQP training is thus done once per reference domain and reference port. In this study, the tolerance is set to $\varepsilon_{\mathrm{EQP}} = 10^{-4}$.

\section{Methods}\label{sec:methods}
This section introduces the four numerical experiments, whose results are presented in Section \ref{sec:results}. The physics problems and the target FOM meshes are described in Section \ref{sec:methods-examples} and the ROM training details are summarized in Section \ref{sec:methods-training}.

\subsection{Numerical examples}\label{sec:methods-examples}
Table~\ref{tab:setup} summarizes the problem setup of each numerical example, including the geometry, material, boundary conditions, and loading, together with the target mesh size and the ROM configuration. The cases encompass two and three dimensions and several typologies and loading combinations. All models are discretized with DG finite elements of order $k=1$. The problem sizes span $1.22$--$7.63 \times 10^{6}$ DOFs, with 4 to 2,400 times smaller training domains. The linear elastic Cases 1-3 employ SIPG with $\alpha = -1$ and $\gamma = (k+1)^2 = 4$, see Equation~\eqref{eq:Bglobal}. For the neo-Hookean Case 4, IIPG with $\alpha = 0$ and $\gamma = 36$ is utilized, see Equation~\eqref{eq:hyperforms}. The direct MUMPS solver \cite{amestoy2001mumps} is utilized to solve the FOM and ROM linear systems of Cases 1-3 and to solve the linear systems of each Newton iteration in Case 4. The cases are implemented in the open-source package scaleupROM \cite{chung2024trainsmall}, based on the packages libROM \cite{choi2019librom} and MFEM \cite{anderson2021mfem}. The input files and scripts that reproduce all four cases and the result figures are available at \url{https://github.com/LLNL/scaleupROM/tree/al/paper-workflow/examples/linelast/paper}.

\begin{table*}[!hbtp]
  \centering
\caption{Setup of the four numerical examples: the target problem of each case and its reduced-order model. The training of each case is given in Tables~\ref{tab:training-case1}--\ref{tab:training-case4}. Case 2 is in SI units and the other cases are dimensionless.}
  \label{tab:setup}
  \tablefont
  \setlength{\tabcolsep}{5.5pt}
  \begin{tabularx}{\textwidth}{@{}l
      >{\hsize=0.9\hsize\linewidth=\hsize\raggedright\arraybackslash}X
      >{\hsize=1.4\hsize\linewidth=\hsize\raggedright\arraybackslash}X
      >{\hsize=0.9\hsize\linewidth=\hsize\raggedright\arraybackslash}X
      >{\hsize=0.9\hsize\linewidth=\hsize\raggedright\arraybackslash}X
      >{\hsize=0.9\hsize\linewidth=\hsize\raggedright\arraybackslash}X@{}}
    \toprule
    & Case 1 & Case 2 & \multicolumn{2}{c}{Case 3} & Case 4 \\
    \cmidrule(lr){4-5}
    & 2D lattice & 2D tower & 3D cube & 3D beams & 3D cube \\
    \midrule
    \multicolumn{6}{@{}l}{\textit{Problem setup}} \\
    DOFs $N$ & $1.22 \times 10^{6}$ & $7.63 \times 10^{6}$ & $1.31 \times 10^{6}$ & $5.23 \times 10^{6}$
      & $4.42 \times 10^{6}$ \\
    Material & Linear elastic & Linear elastic & Linear elastic & Linear elastic & Neo-Hookean \\
    \addlinespace[3pt]
    \cell{Material\\ parameters} & \cell{$\lambda = 1$\\ $\mu = 1$}
      & \cell{$\lambda = 3.8 \times 10^{9}$\\ $\mu = 7.7 \times 10^{8}$} & \cell{$\lambda = 5.7$\\ $\mu = 3.8$}
      & \cell{$\lambda = 5.7$\\ $\mu = 3.8$} & \cell{$K = 10$\\ $\mu = 1$} \\
    \addlinespace[3pt]
    Clamped & Left edge & Bottom edge & Bottom face & Simply supported & Bottom face \\
    Loaded & Right edge & Left edge & Top face & Top, middle & Top face \\
    Load & Displacement & Wind traction & Displacement & Traction & Displacement \\
    DG form & SIPG & SIPG & SIPG & SIPG & IIPG \\
    \midrule
    \multicolumn{6}{@{}l}{\textit{Reduced-order model}} \\
    Components & Joint, Rods & Joint, Beam, Column & Unit cell & Unit cell & Unit cell \\
    Element type & Quadrilateral & Triangle & Tetrahedron & Tetrahedron & Tetrahedron \\
    Training sets & 1 & 2 & 3 & 3 & 1 \\
    Training table & Table~\ref{tab:training-case1} & Table~\ref{tab:training-case2}
      & Table~\ref{tab:training-case3} & Table~\ref{tab:training-case3}
      & Table~\ref{tab:training-case4} \\
    \bottomrule
  \end{tabularx}
\end{table*}

\subsection{Case 1: 2D lattice}
\begin{figure*}[!hbtp]
  \centering
  \fitline{\panel{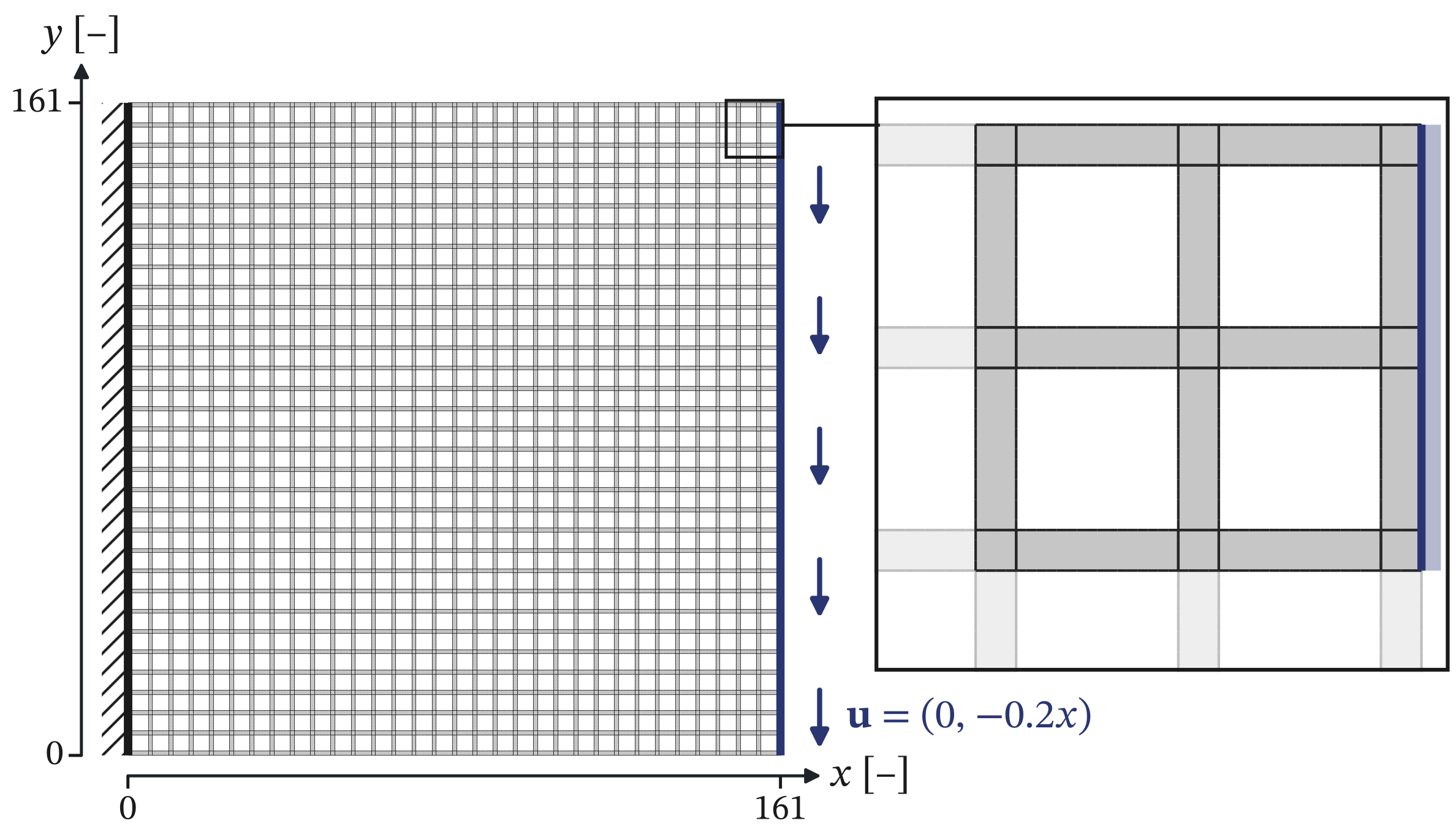}{a}}\par\medskip
  \fitline{\panel{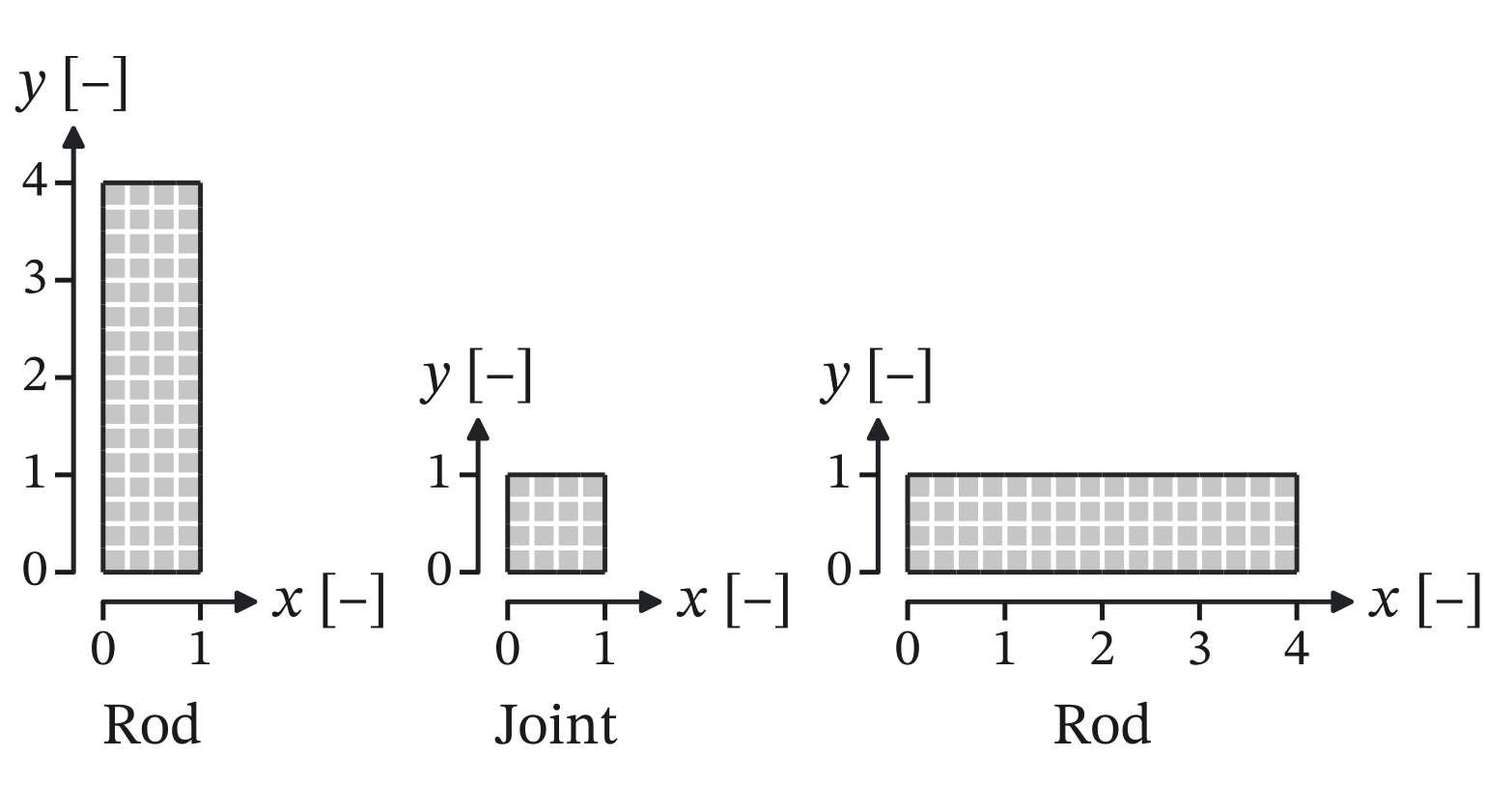}{b}}
  \caption{Case 1. (a) problem setup and (b) reference components. The lattice has $32 \times 32$ cells ($1.22 \times 10^{6}$ DOFs) and is clamped on the left edge, with a prescribed downward displacement on the right edge. The inset shows the top right corner. The vertical rod, joint and horizontal rod are meshed with 64, 16 and 64 quadrilateral elements. In all setup figures, hatching marks a clamped boundary, navy a prescribed displacement, dark red a prescribed traction and the light red arrow $\mathbf{g}$ gravity.}
  \label{fig:case1}
\end{figure*}

Figure \ref{fig:case1}a shows Case 1's problem setup, a 2D square lattice which is clamped at $x = 0$ and has a prescribed downward displacement in its free end, at $x = 161$. The length units are dimensionless. The lattice is made up of three components: a horizontal and a vertical rod, and a joint, rigidly connected into 32×32
cells. The components, meshed with 2D quadrilateral elements, are shown in Figure \ref{fig:case1}b. 

\subsection{Case 2: 2D frame tower}
\begin{figure*}[!hbtp]
  \centering
  \fitline{\panel{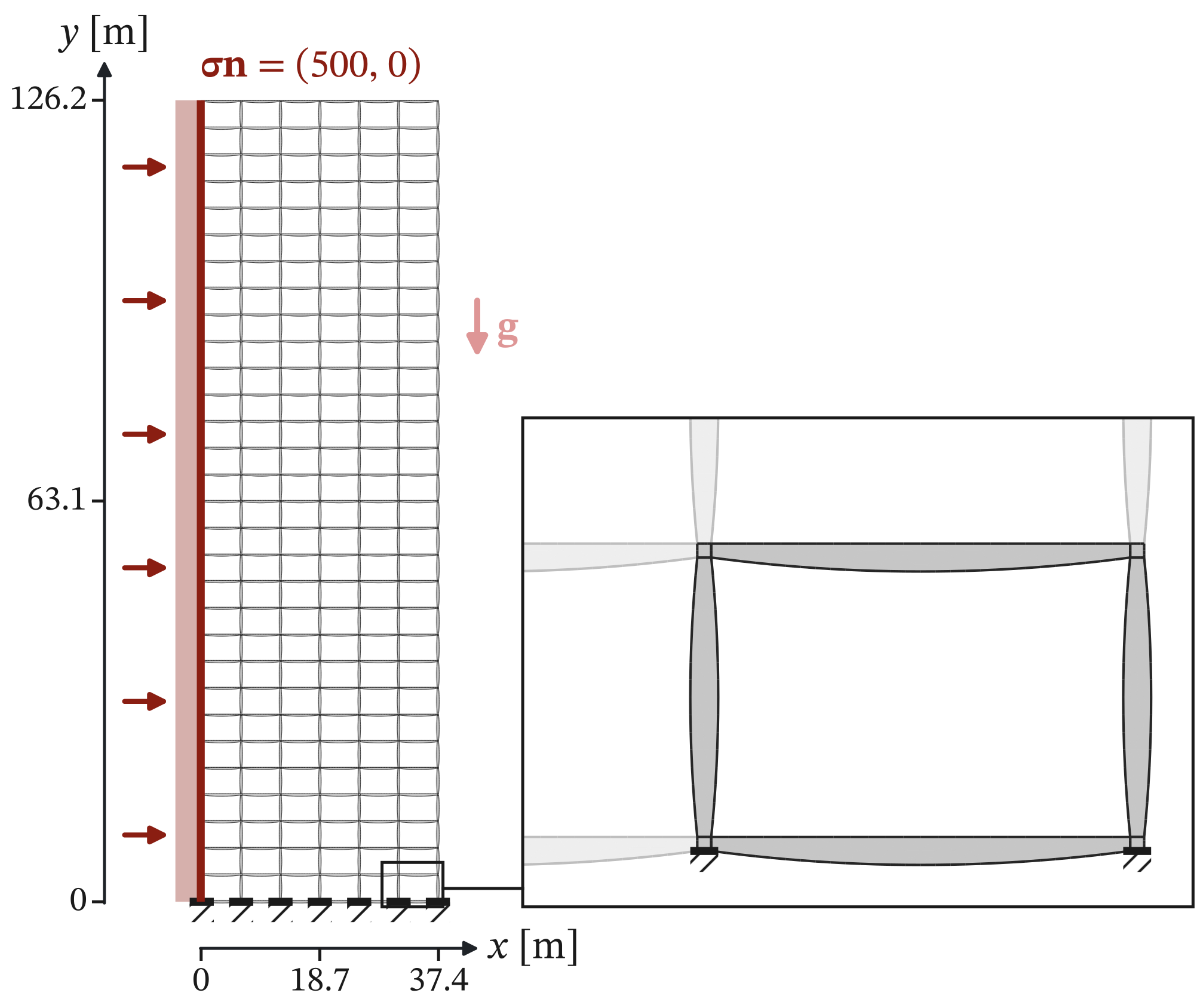}{a}}\par\medskip
  \fitline{\panel{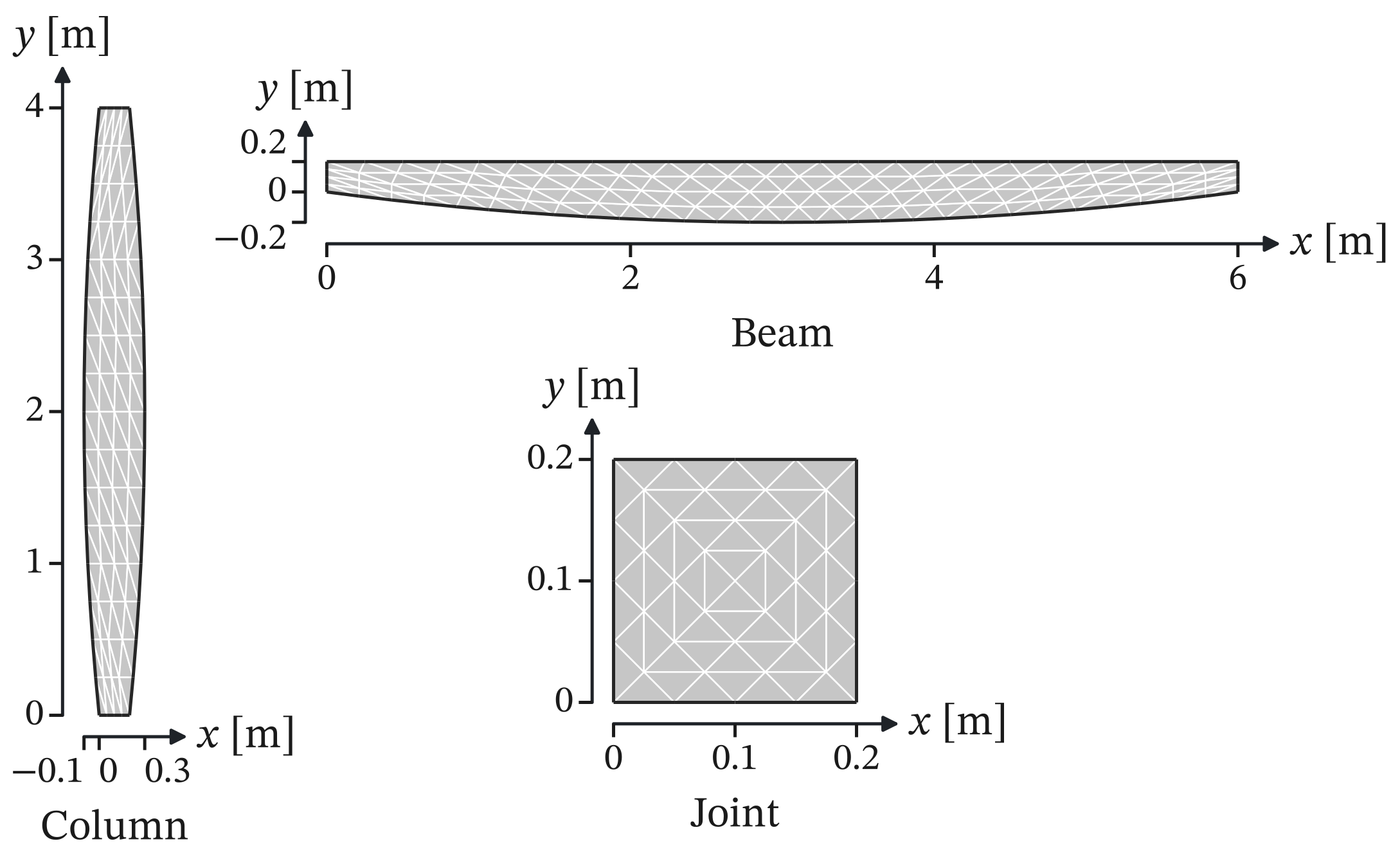}{b}}
  \caption{Case 2. (a) problem setup and (b) reference components. The tower has six bays and 30 stories ($7.63 \times 10^{6}$ DOFs), is clamped at the base joints and is loaded by self-weight and a uniform horizontal traction on the left edge. The inset shows the bottom right bay. The column and beam are deepest at mid-length. The column, beam and joint are meshed with 2048, 3328 and 1024 triangular elements.}
  \label{fig:case2}
\end{figure*}

The second numerical case study considers a two-dimensional tower (Figure \ref{fig:case2}a) made out of joint, beam, and column components (Figure \ref{fig:case2}b). The tower is clamped to the ground at the bottom joints, and the left side ($x = 0$) has a prescribed horizontal load of 0.5 $\mathrm{kN/m}$ in the $x$-direction. In addition, the tower is loaded by a vertical body force $\rho g =0.77\; \mathrm{kN/m^2}$.

\FloatBarrier 
\subsection{Design loading combinations}\label{sec:design-loads}
\begin{figure*}[!hbtp]
  \centering
  \printfig{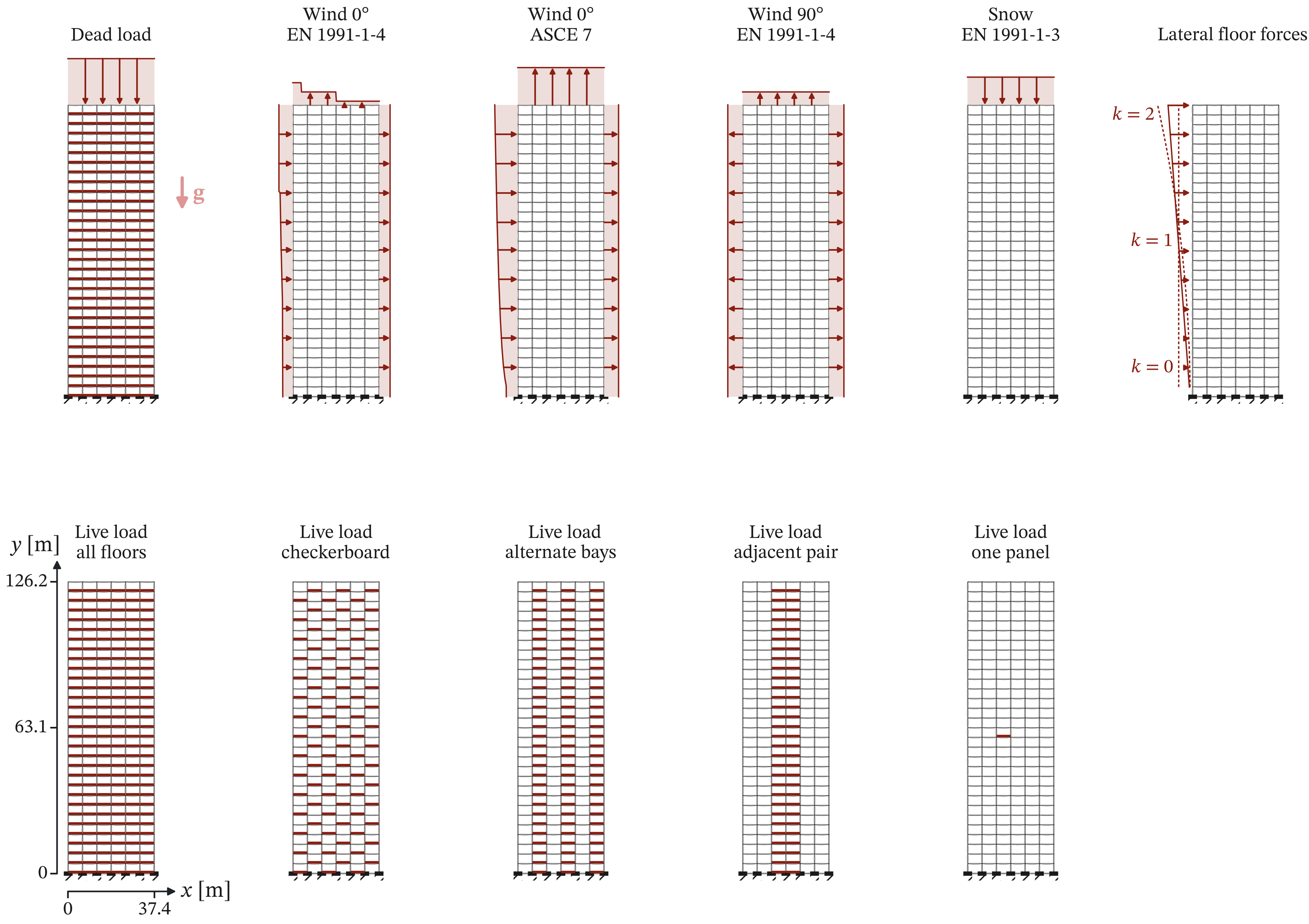}
  \caption{Case 2. Design load cases, none of which is part of the training. The top row shows dead load, wind at 0\textdegree{} after EN 1991-1-4 and after ASCE 7, wind at 90\textdegree{} after EN 1991-1-4, snow after EN 1991-1-3 and lateral floor forces. The bottom row shows live load on all floors, in a checkerboard, on alternate bays, on an adjacent pair of bays and on one panel. The lateral floor forces hold four cases, seismic forces with $k = 1$ and $k = 2$ and notional forces ($k = 0$) after EN 1993-1-1 and AISC 360, which gives 14 cases in total. The base joints are clamped in every case.}
  \label{fig:case2-loadcases}
\end{figure*}

In addition to a study on the accuracy and speedup of the method on a target FOM loading, Case 2 is evaluated, without retraining, on loading combinations common in structural design. Those are illustrated in Figure \ref{fig:case2-loadcases} and enumerated below:

\begin{enumerate}
  \item Dead load: self-weight, and 4.0\,kN/m$^2$ dead load on the floors and 2.0\,kN/m$^2$ dead load on the roof.
  \item Wind 0\textdegree, EN 1991-1-4 \cite{en1991-1-4}: 0.8\,kN/m$^2$ pressure load on the windward facade, suction on the leeward facade and the roof.
  \item Wind 0\textdegree, ASCE 7-16 \cite{asce7-16}: 1.46\,kN/m$^2$ windward pressure load increasing with building height, suction on the leeward facade and the roof.
  \item Wind 90\textdegree, EN 1991-1-4 \cite{en1991-1-4}: wind load on the building front, suction on both side facades and the roof.
  \item Snow, EN 1991-1-3 \cite{en1991-1-3}: 1.5\,kN/m$^2$, uniform snow load on the roof.
  \item Lateral floor forces: horizontal floor forces proportional to building height, seismic with base-shear coefficient 0.10 and $k = 1, 2$ \cite{en1998-1, asce7-16}, notional sway with $k = 0$ \cite{en1993-1-1, aisc360-16}.
  \item Live load, all floors: 3.0\,kN/m$^2$ (category B) on every floor above ground level \cite{en1991-1-1}.
  \item Live load, checkerboard, 3.0\,kN/m$^2$.
  \item Live load, alternate bays, 3.0\,kN/m$^2$.
  \item Live load, adjacent pair of bays, 3.0\,kN/m$^2$.
  \item Live load, one panel, 3.0\,kN/m$^2$.
\end{enumerate}

\subsection{Case 3: 3D octet truss, linear elasticity}\label{sec:case3-setup}
\begin{figure*}[!hbtp]
  \centering
  \fitline{\panel{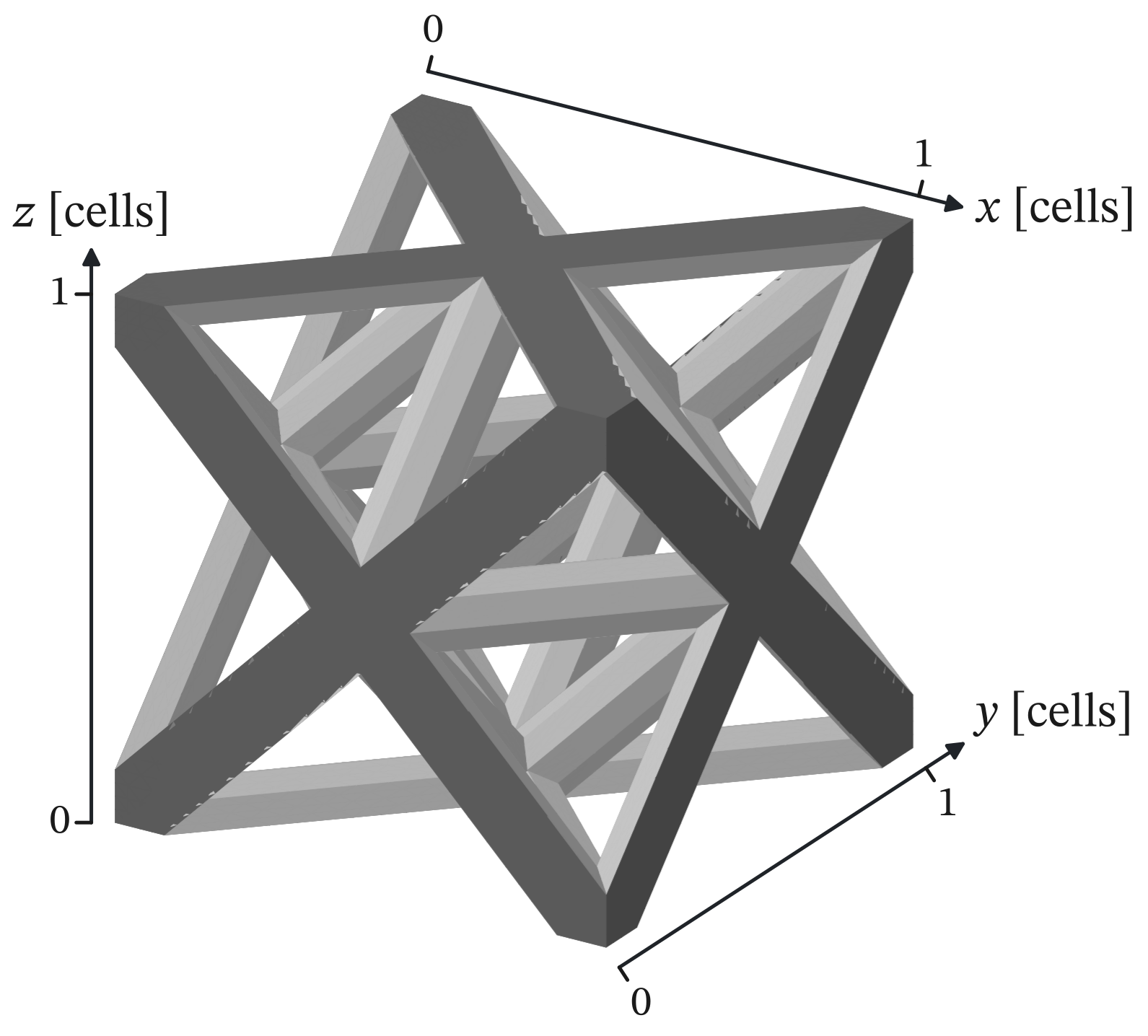}{a}\hspace{6mm}\panel{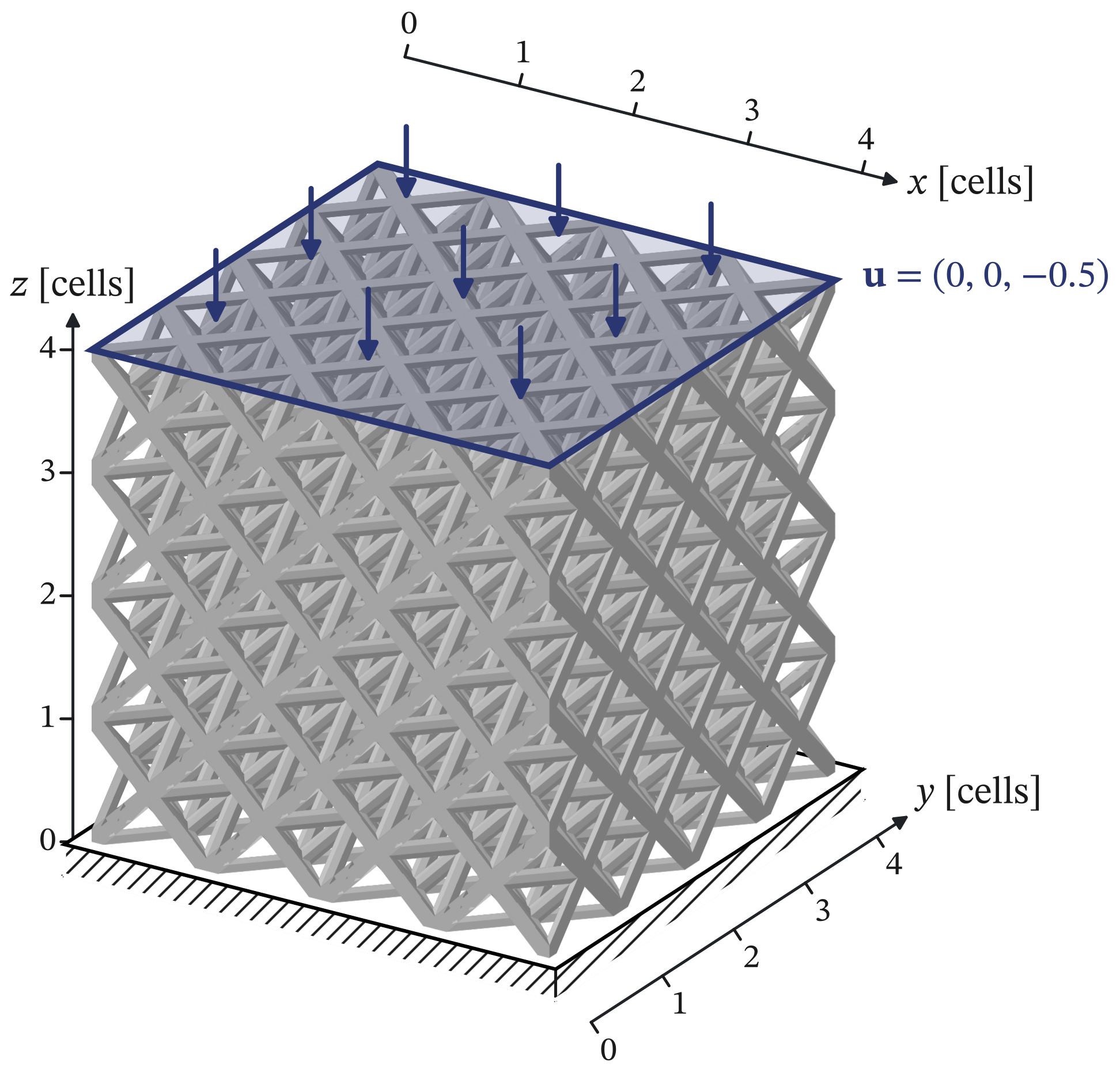}{b}}\par\medskip
  \fitline{\panel{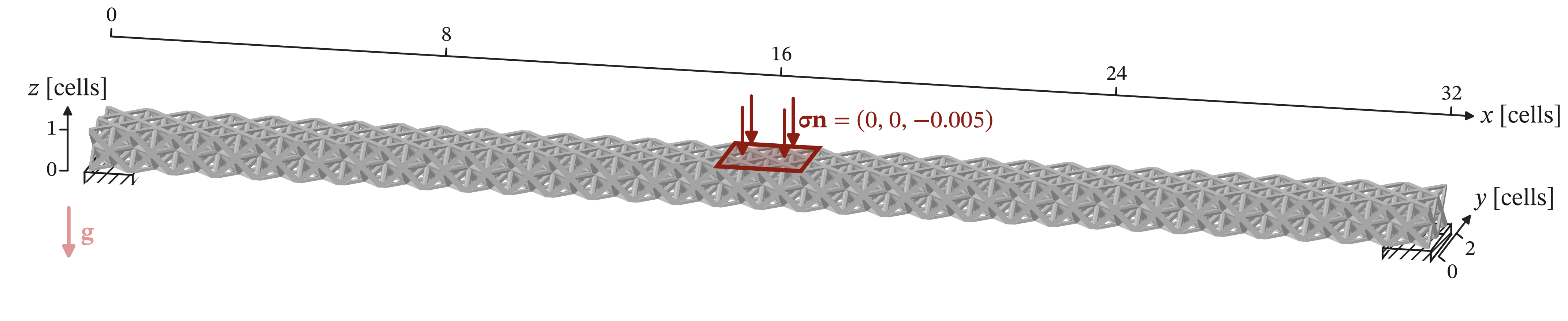}{c}}\par\medskip
  \fitline{\panel{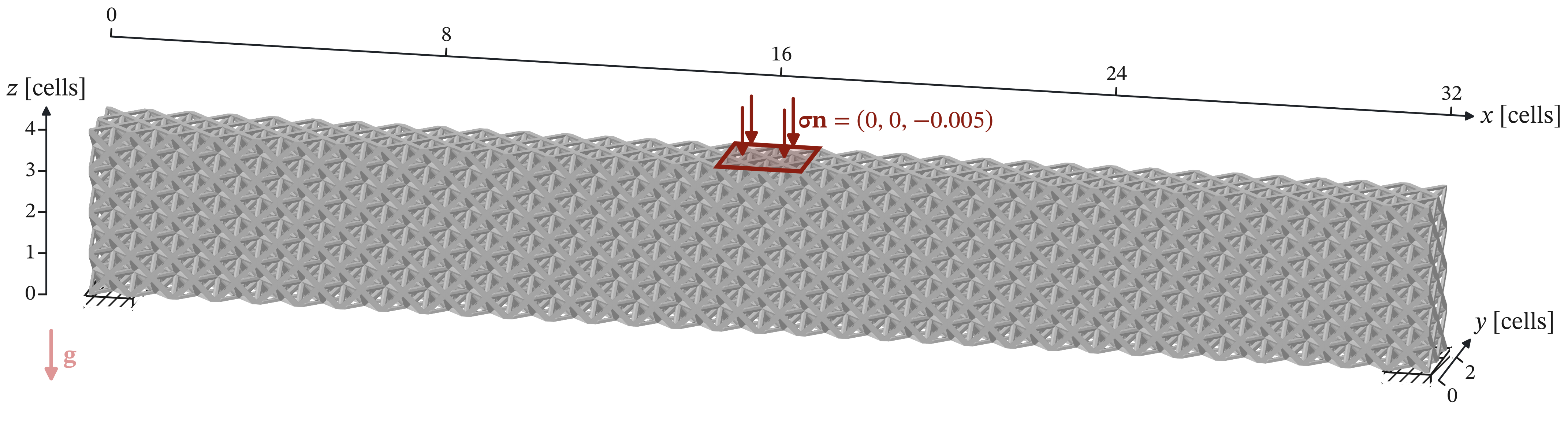}{d}}
  \caption{Case 3. (a) reference component, (b) cube, (c) slim beam and (d) thick beam problem setups. The unit cell is meshed with 1704 tetrahedral elements. The cube has $4 \times 4 \times 4$ cells ($1.31 \times 10^{6}$ DOFs) and is clamped on the bottom face, with a prescribed downward displacement on the top face. The slim beam has $32 \times 2 \times 1$ cells ($1.31 \times 10^{6}$ DOFs) and the thick beam $32 \times 2 \times 4$ cells ($5.23 \times 10^{6}$ DOFs). Both beams are clamped on a patch of the bottom face at each end and loaded by self-weight and a downward traction on a patch of the top face at midspan. One reduced basis is used for all three problems.}
  \label{fig:case3}
\end{figure*}

The third case considers three dimensional structures made out of octet truss cells, which have translational symmetry (Figure \ref{fig:case3}a). The reference component is assembled into a cube shaped configuration, with a prescribed displacement on the top face (Figure \ref{fig:case3}b) and to beam shaped problem configurations of different thickness (Figures \ref{fig:case3}c-d). The beam shaped configurations are simply supported, and loaded with a distributed vertical load mid-span, in addition to self weight. A single basis for the octet truss is trained and the speedup and accuracy are evaluated on the cube configuration as well as the beam configurations to gauge the ability of the ROM to generalize.

\subsection{Case 4: 3D octet truss, neo-Hookean elasticity}\label{sec:case4-setup}
\begin{figure*}[!hbtp]
  \centering
  \printfig{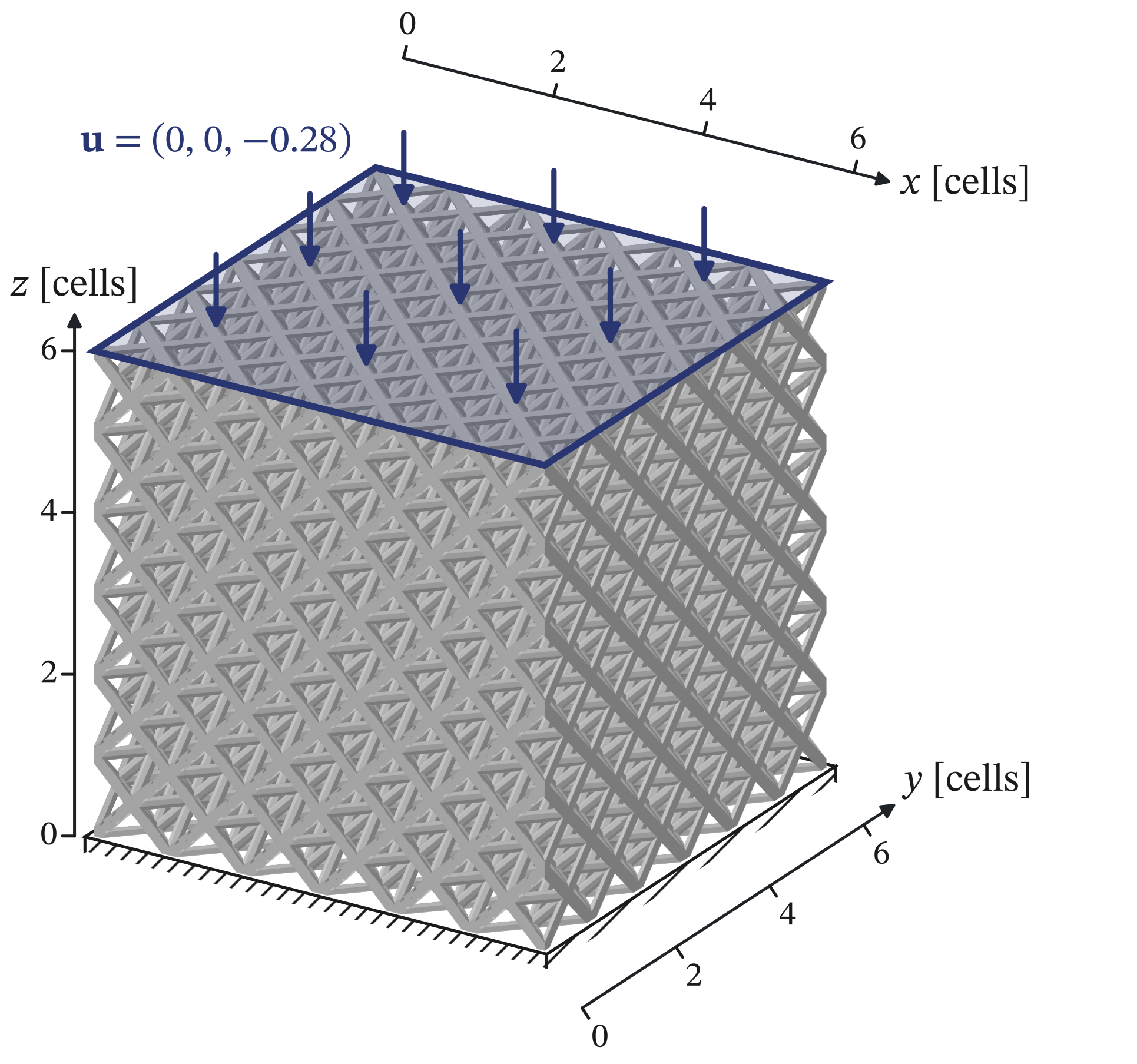}
  \caption{Case 4. Problem setup. The cube has $6 \times 6 \times 6$ octet-truss cells ($4.42 \times 10^{6}$ DOFs) with neo-Hookean material, is clamped on the bottom face and is compressed by a prescribed displacement on the top face, applied in five equal load steps.}
  \label{fig:case4}
\end{figure*}

The fourth case utilizes the octet truss cell of Case 3, with neo-Hookean material. The configuration is a $6\times6\times6$ cube of unit cells (Figure \ref{fig:case4}), clamped at the bottom and with a prescribed vertical displacement on the top face, applied in five equal load steps to ensure convergence of the Newton solver.

\subsection{Training}\label{sec:methods-training}
The training procedure for the component ROMs involves collecting snapshot matrices from the high fidelity solves. Two types of snapshot generations are broadly considered: individual component sampling \cite{chung2024trainsmall} and small assembly sampling \cite{chung2024trainsmall, chung2024navierstokes}. For each solution, the displacement field of each subdomain is added to the snapshot matrix of its reference component $\mathbf{Q}_r$. To ensure a rich variety of snapshots, improving generalization, random BCs are applied to the training assemblies by sampling input parameters of a forcing function \cite{chung2024trainsmall}. Following the formation of $\mathbf{Q}_r$, the ROM is formed, as described in Section \ref{sec:theory}. The number of snapshots for each case is summarized in Table \ref{tab:components} and the details of the training implementation for each case are described in the following subsections. 

\begin{table}[H]
  \centering
  \caption{Reference component snapshots by case}
  \label{tab:components}
  \tablefont
  \begin{tabular}{@{}llrrr@{}}
    \toprule
    & Component & Elements & $N_r$ & Snapshots \\
    \midrule
    Case 1 & Joint & 16 & 128 & 2400 \\
      & Rod, horizontal & 64 & 512 & 1200 \\
      & Rod, vertical & 64 & 512 & 1200 \\
    \midrule
    Case 2 & Joint & 1024 & 6144 & 2520 \\
      & Beam & 3328 & 19\,968 & 1420 \\
      & Column & 2048 & 12\,288 & 1420 \\
    \midrule
    Case 3 & Unit cell & 1704 & 20\,448 & 15\,840 \\
    \midrule
    Case 4 & Unit cell & 1704 & 20\,448 & 48 \\
    \bottomrule
  \end{tabular}
\end{table}

\subsection{Case 1}
\begin{figure*}[!hbtp]
  \centering
  \printfig{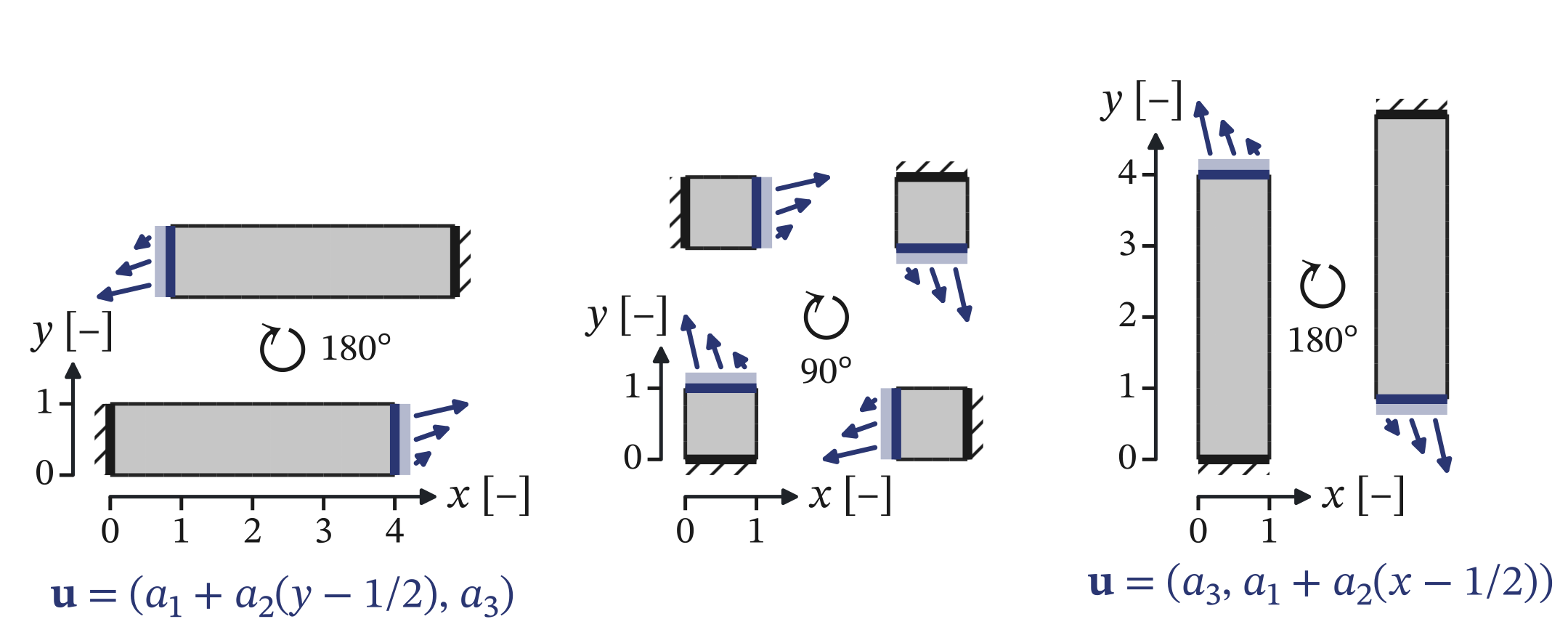}
\caption{Case 1. Snapshot generation on the horizontal rod (left), joint (middle) and vertical rod (right). Each component is clamped at one end and given the end displacement of Table~\ref{tab:training-case1} at the opposite end, which combines an axial stretch $a_1$, a rotation $a_2$ and a transverse shift $a_3$. The clamped and loaded ends are rotated by $90^\circ$ through the four ports of the joint and by $180^\circ$ on the rods, so that every port is both clamped and loaded.}
  \label{fig:case1-training}
\end{figure*}

For Case 1, the snapshots for training are generated through individual component sampling. Specifically, each component is prescribed with random displacements at one end and clamped in the other. Table \ref{tab:training-case1} describes these parameterized displacements along with the parameter bounds. As shown in Figure \ref{fig:case1-training}, the BCs are swapped between different ports of the components, in order to enrich the sampling. BCs are applied on all 4 ports for the joint components and on the two short ports on the rods.

\begin{table}[H]
  \centering
  \caption{Case 1, snapshot generation  }
  \label{tab:training-case1}
  \tablefont
  \begin{tabular}{@{}ll@{}}
    \toprule
    Loading & End displacement \\
    \midrule
    Domain & Individual components \\ \addlinespace
    Forcing function & \cell{$\mathbf{u} = (a_1 + a_2(y - 1/2),\, a_3)$ on the right end\\
      $\mathbf{u} = \mathbf{0}$ on the left end} \\ \addlinespace
    Number of parameters & 3 \\ \addlinespace
    Bounds & $a_i \in [-3, 3]$ \\ \addlinespace
    Snapshots & 4800 \\
    \bottomrule
  \end{tabular}
\end{table}

\subsection{Case 2}
\begin{figure*}[!hbtp]
  \centering
  \fitline{\panel{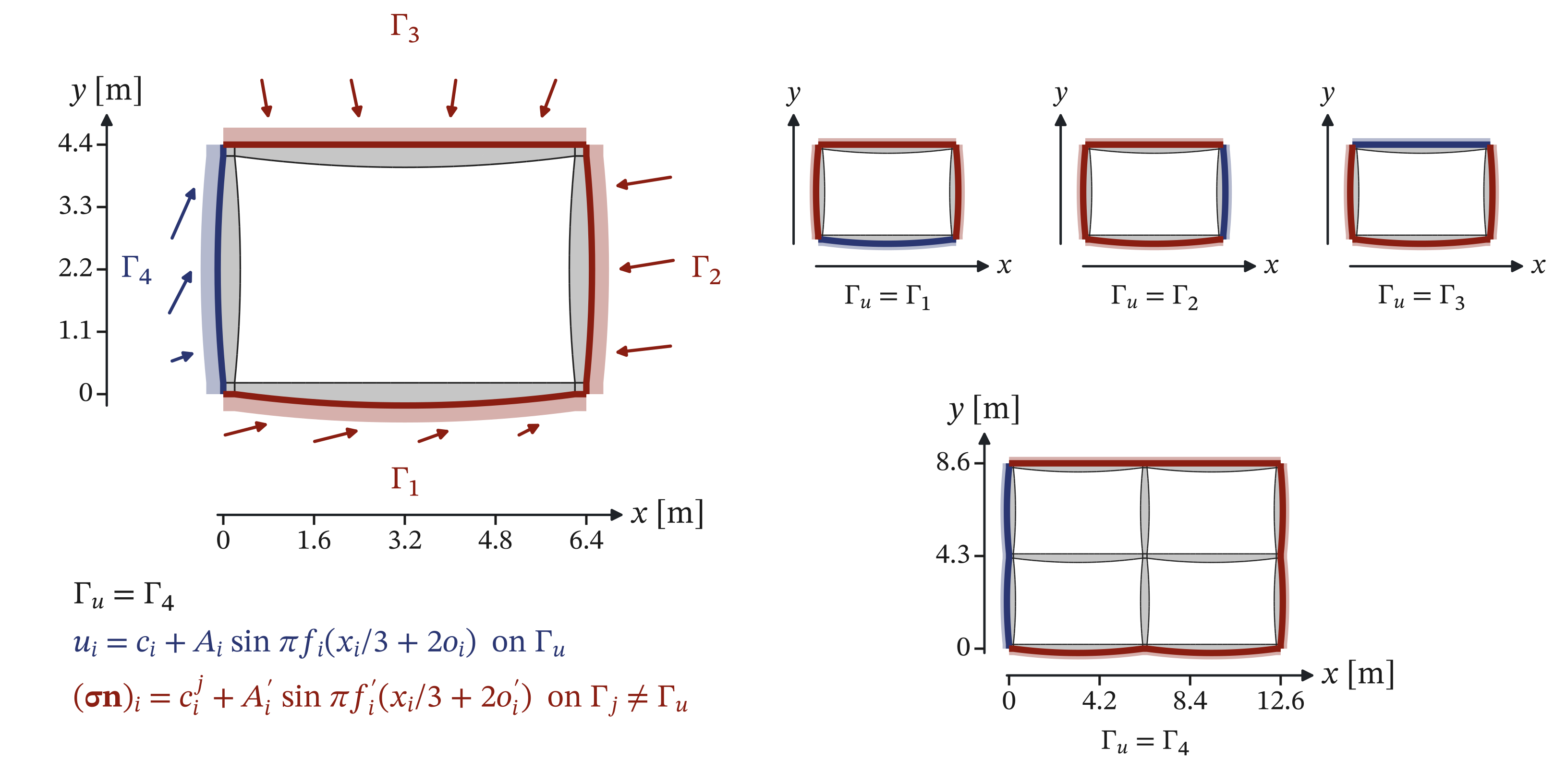}{a}}\par\medskip
  \fitline{\panel{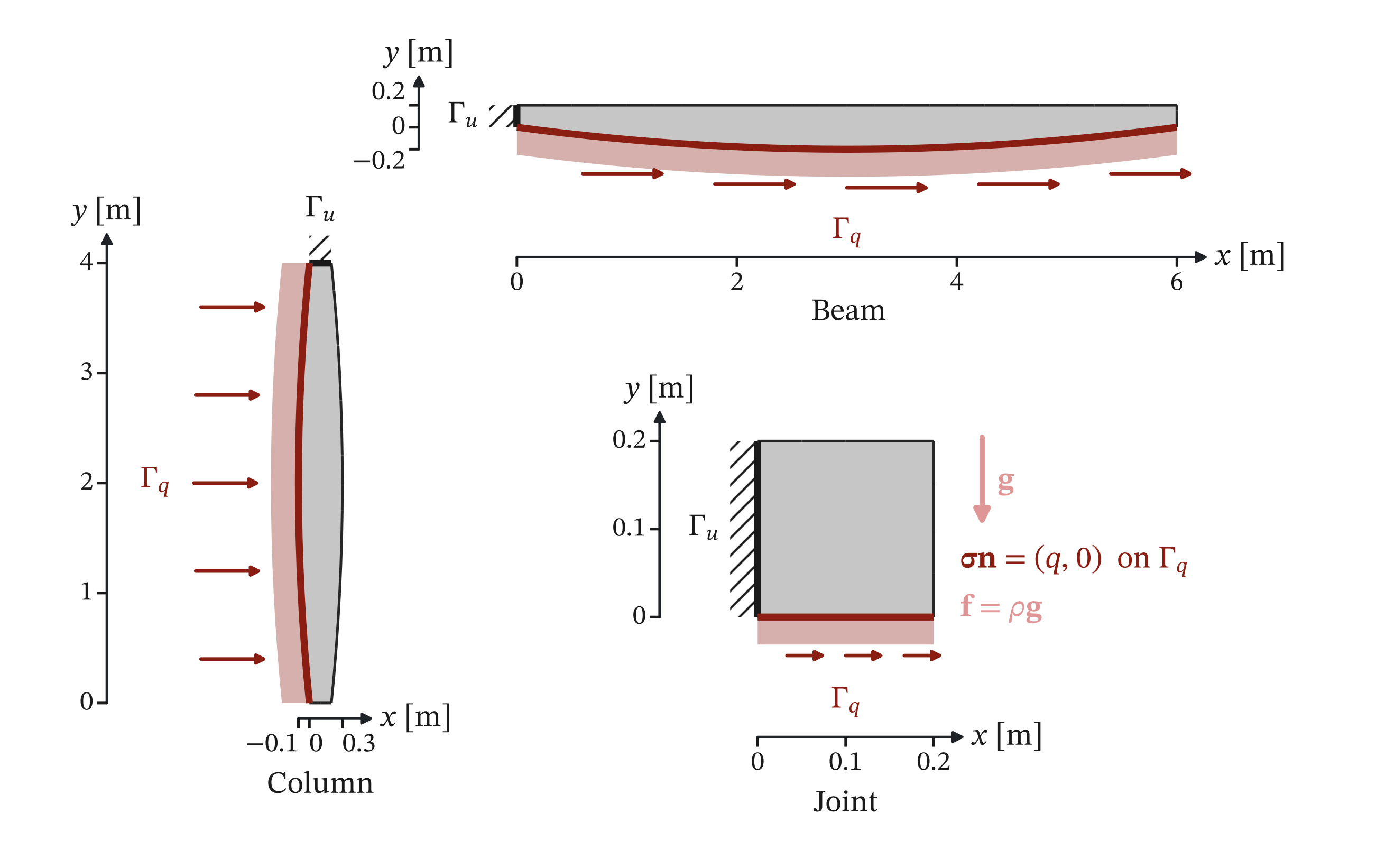}{b}}
\caption{Case 2. (a) snapshot generation with sine forcing and (b) individual component sampling. In (a), a $1 \times 1$ bay ($8.9 \times 10^{4}$ DOFs) and an assembly of $2 \times 2$ bays ($2.5 \times 10^{5}$ DOFs) are given a sinusoidal displacement on one side $\Gamma_u$ and sinusoidal tractions on the other sides. On the $1 \times 1$ bay, $\Gamma_u$ is rotated through all four sides. In (b), each component is clamped at one end $\Gamma_u$ and loaded by self-weight and a uniform traction on $\Gamma_q$. The parameters are listed in Table~\ref{tab:training-case2}.}
  \label{fig:case2-training}
\end{figure*}

In the second case, a combined snapshot generation approach was employed with both individual component sampling and small FOM sampling. This approach is summarized in Table \ref{tab:training-case2}. For the individual component sampling, traction forces are applied to the components along with a gravitational self weight (Figure \ref{fig:case2-training}b). The small FOM sample has a more complex sinusoidal forcing, both for displacements on faces designated $\Gamma_u$ and tractions on $\Gamma_j$ (Figure \ref{fig:case2-training}a). These BCs are applied to the outer faces of two assemblies: a $1\times 1$ grid and a $2\times 2$ grid and on the $1\times 1$ grid the applied BC faces are rotated through all four sides. The multiple grid small FOMs allow the snapshots to capture a larger range of displacement fields, and internal reactions due to coupling between components.

\begin{table*}[!hbtp]
  \centering
  \caption{Case 2, snapshot generation}
  \label{tab:training-case2}
  \tablefont
  \setlength{\tabcolsep}{9pt}
  \newcommand{\rowrule}{\cmidrule(r){1-1}\cmidrule(lr){2-2}\cmidrule(l){3-3}}
  \begin{tabular}{@{}lll@{}}
    \toprule
    Loading & Sine forcing & Traction + gravity \\
    \midrule
    Domain & \cell[1.6]{$1 \times 1$ grid\\ $2 \times 2$ grid} & Individual components \\ \rowrule
    Forcing function
      & \cell[1.6]{$u_i = c_i^u + A_i^u \sin \pi f_i^u (x_i/3 + 2 o_i^u)$ on $\Gamma_u$\\
        $(\boldsymbol{\sigma}\mathbf{n})_i = c_i^q + A_i^q \sin \pi f_i^q (x_i/3 + 2 o_i^q)$
        on $\Gamma_j \neq \Gamma_u$}
      & \cell[1.6]{$\boldsymbol{\sigma}\mathbf{n} = q\,\hat{\mathbf{x}}$ on $\Gamma_q$\\
        $\mathbf{f} = -\rho g\,\hat{\mathbf{y}}$\\
        $\mathbf{u} = \mathbf{0}$ on $\Gamma_u$} \\ \rowrule
    Number of parameters & 20 & 2 \\ \rowrule
    Bounds & \cell[1.6]{$c_i^u \in [0, 1]$, $A_i^u \in [-1, 1]$\\
        $c_i^q, A_i^q \in [-5, 5] \times 10^{4}$\\
        $f_i^u, f_i^q \in [0.1, 1]$\\ $o_i^u, o_i^q \in [0, 1]$}
      & \cell[1.6]{$q \in [-500, 500]$\\ $\rho \in [0, 157]$} \\ \rowrule
    Snapshots & 5300 & 60 \\
    \bottomrule
  \end{tabular}
\end{table*}

\subsection{Case 3}
\begin{figure*}[!hbtp]
  \centering
  \printfig{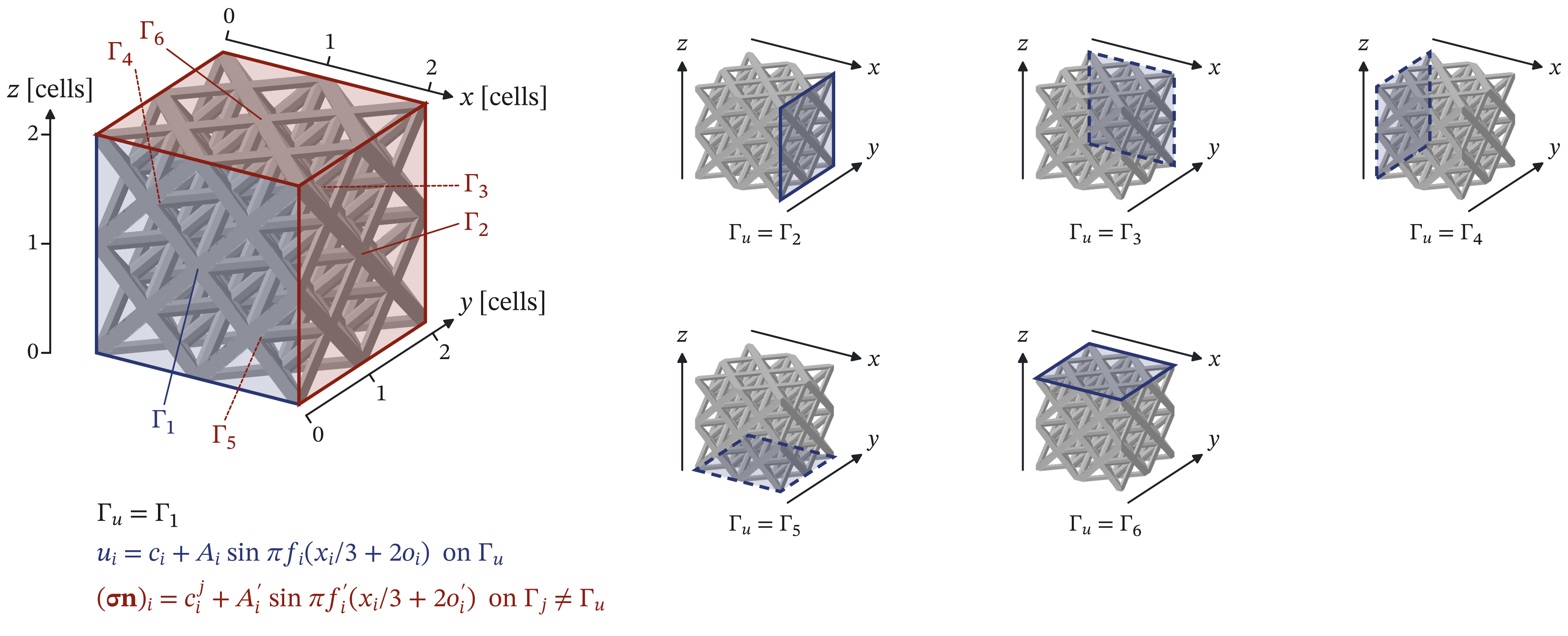}
\caption{Case 3. Snapshot generation with sine forcing on a $2 \times 2 \times 2$ cell assembly ($1.6 \times 10^{5}$ DOFs). A sinusoidal displacement is prescribed on one face $\Gamma_u$ and sinusoidal tractions on the other five faces, as in Case 2 but with three displacement components. Left: the faces $\Gamma_1$ to $\Gamma_6$ and the setup with $\Gamma_u = \Gamma_1$. Right: the five other choices of $\Gamma_u$.}
  \label{fig:case3-training-coupled}
\end{figure*}

\begin{figure*}[!hbtp]
  \centering
  \printfig{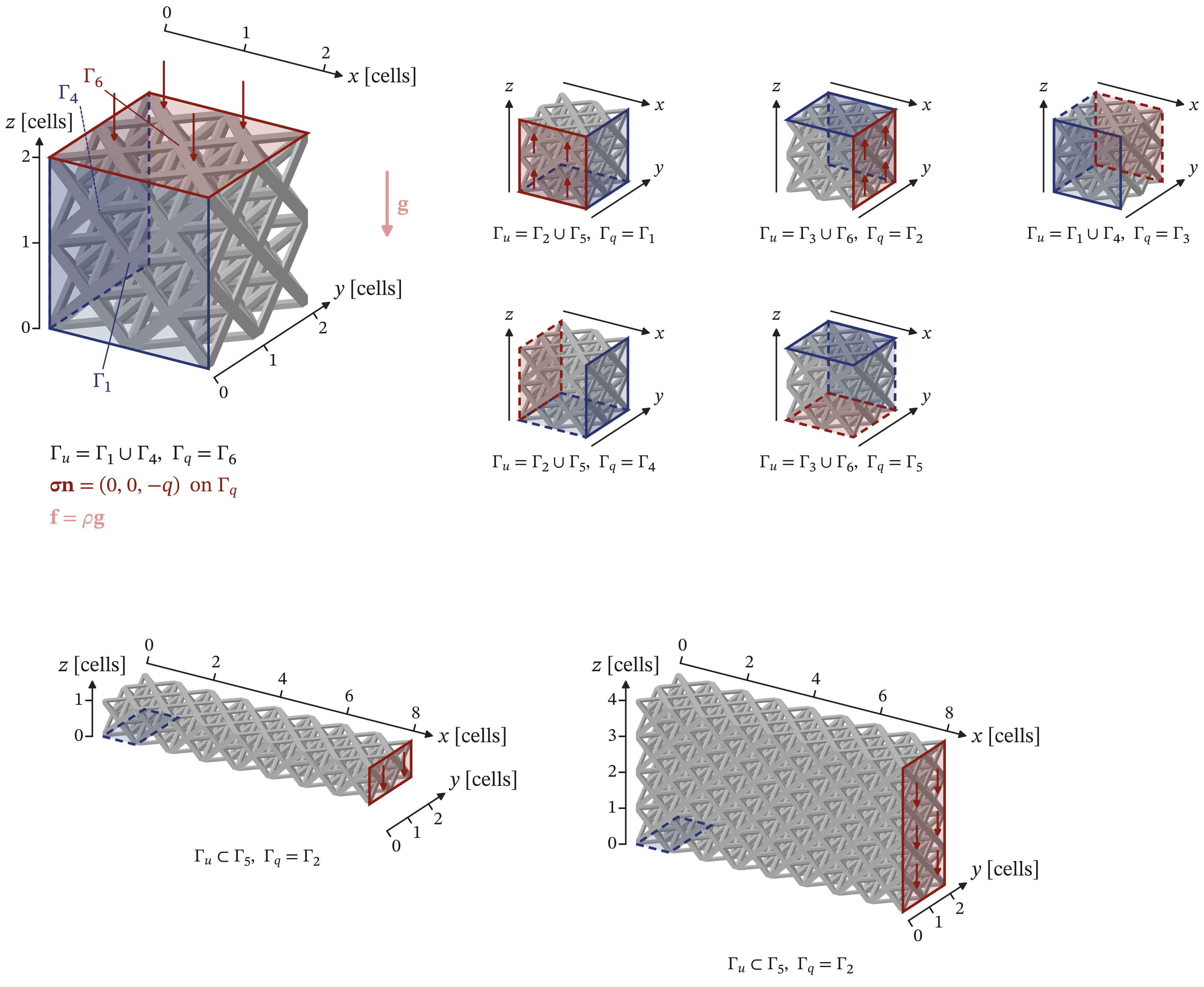}
\caption{Case 3. Snapshot generation with traction and gravity. Top: the $2 \times 2 \times 2$ cell assembly, clamped on two faces $\Gamma_u$ and loaded by self-weight and a uniform vertical traction on a third face $\Gamma_q$, in six arrangements. Bottom: cantilever strips of $8 \times 2 \times 1$ and $8 \times 2 \times 4$ cells ($3.3 \times 10^{5}$ and $1.31 \times 10^{6}$ DOFs), cut from the slim and thick beams of Figure~\ref{fig:case3}, clamped on a patch of the bottom face at one end and loaded by self-weight and a vertical traction on the free end.}
  \label{fig:case3-training-beam}
\end{figure*}

Case 3 employs another combined approach for generating its snapshots. In this case, the same type of forcings as in case 2 (gravity + traction and sinusoidal forcing) are applied in three dimensions to a $2\times 2\times 2$ unit cube (Figure \ref{fig:case3-training-coupled}). To further enrich the snapshots and enable generalization for beam like structures, cantilever beam like small FOMs are employed with applied traction and gravity load BCs (Figure \ref{fig:case3-training-beam}). The full set of snapshot generation loading combinations are presented in Table \ref{tab:training-case3}.

\begin{table*}[!hbtp]
  \centering
  \caption{Case 3, snapshot generation}
  \label{tab:training-case3}
  \tablefont
  \setlength{\tabcolsep}{6pt}
  \newcommand{\rowrule}{\cmidrule(r){1-1}\cmidrule(lr){2-2}\cmidrule(lr){3-3}\cmidrule(l){4-4}}
  \begin{tabular}{@{}llll@{}}
    \toprule
    Loading & Sine forcing & Traction + gravity, cube & Traction + gravity, beam \\
    \midrule
    Domain & $2 \times 2 \times 2$ cells & $2 \times 2 \times 2$ cells
      & \cell[1.6]{$8 \times 2 \times 1$ cells\\ $8 \times 2 \times 4$ cells} \\ \rowrule
    Forcing function & \cell[1.6]{as Case 2,\\ $i = 1, 2, 3$}
      & \multicolumn{2}{l}{\cell[1.6]{$\boldsymbol{\sigma}\mathbf{n} = -q\,\hat{\mathbf{z}}$ on $\Gamma_q$\\
        $\mathbf{f} = -\rho g\,\hat{\mathbf{z}}$\\
        $\mathbf{u} = \mathbf{0}$ on $\Gamma_u$}} \\ \rowrule
    Number of parameters & 36 & 2 & 2 \\ \rowrule
    Bounds & \cell[1.6]{$c_i^u, A_i^u, c_i^q, A_i^q \in [-1, 1]$\\ $f_i^u, f_i^q \in [0.1, 1]$\\
        $o_i^u, o_i^q \in [0, 1]$}
      & \cell[1.6]{$q \in [-1.25, 1.25]$\\ $g \in [0, 3000]$}
      & \cell[1.6]{$q \in [-0.01, 0.01]$\\ $g \in [0, 0.002]$} \\ \rowrule
    Snapshots & 9600 & 1440 & 4800 \\
    \bottomrule
  \end{tabular}
\end{table*}

\subsection{Case 4}
\begin{figure*}[!hbtp]
  \centering
  \fitline{\panel{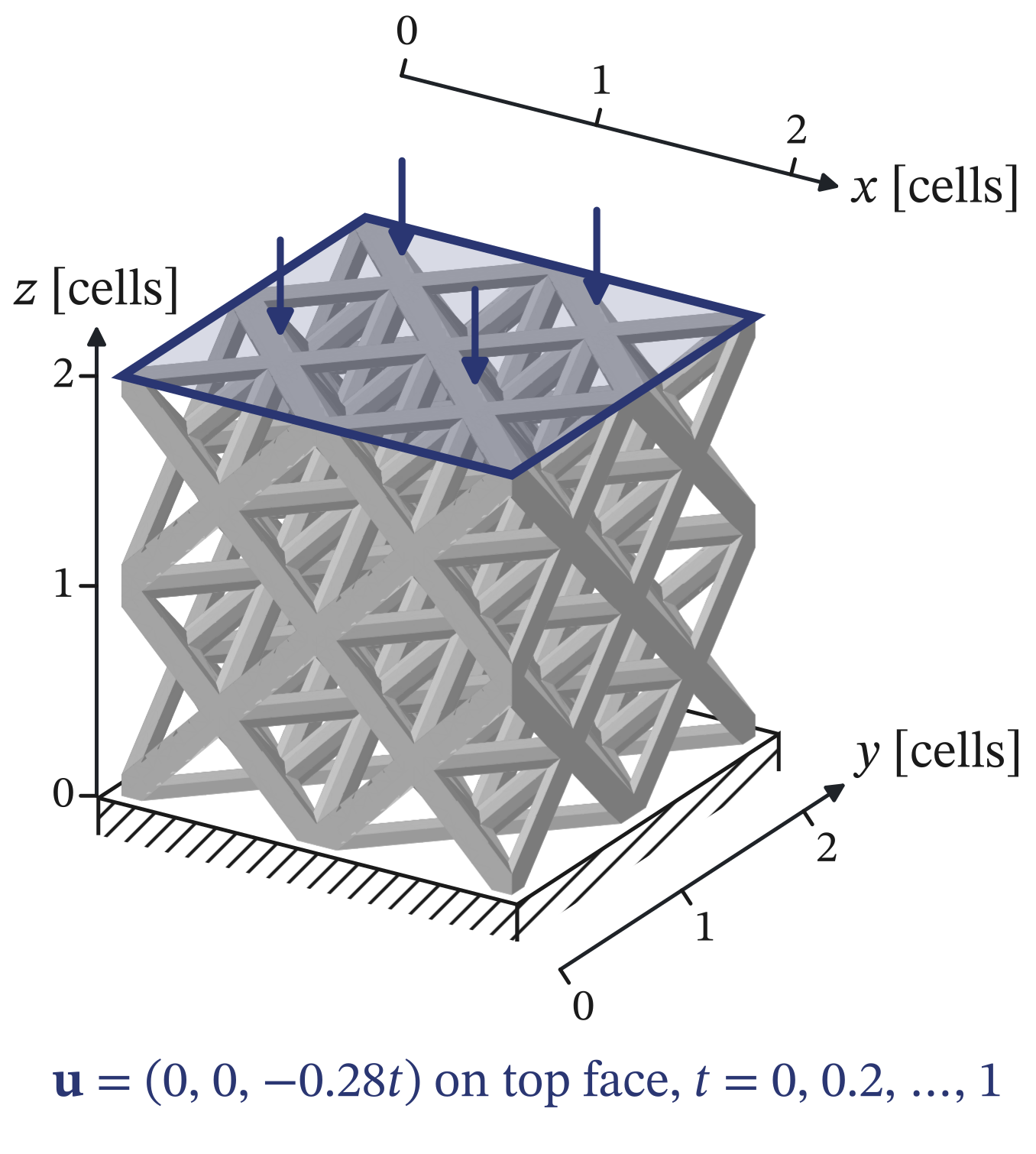}{a}}\par\medskip
  \fitline{\panel{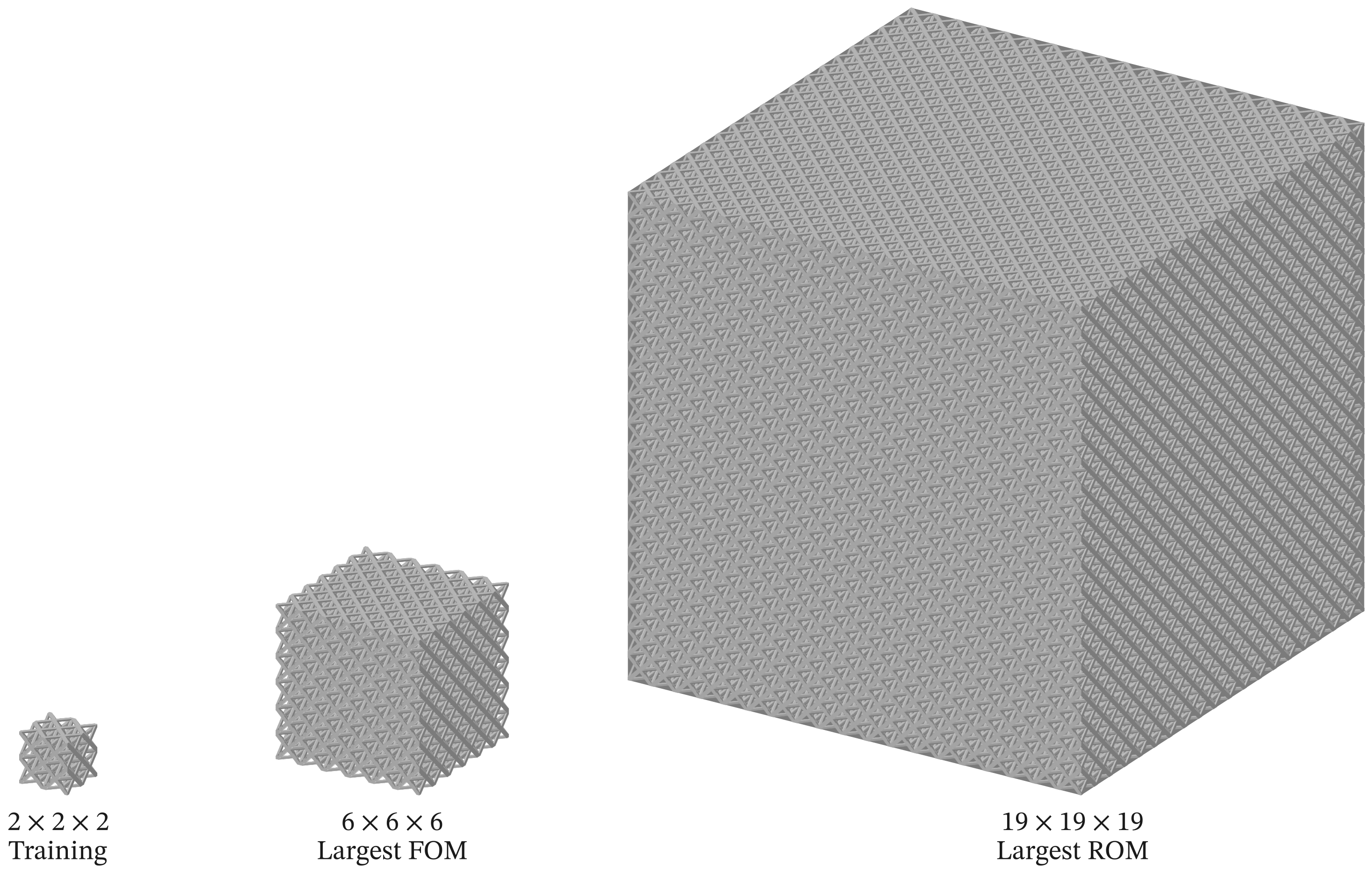}{b}}
\caption{Case 4. (a) snapshot generation and (b) problem sizes. The training assembly has $2 \times 2 \times 2$ cells ($1.6 \times 10^{5}$ DOFs), is clamped on the bottom face and has its top displacement ramped in five load steps, with snapshots taken at every step. Panel (b) shows the training assembly, the largest cube compared against the FOM ($6 \times 6 \times 6$ cells) and the largest cube solved with the ROM alone ($19 \times 19 \times 19$ cells, $1.40 \times 10^{8}$ DOFs), drawn to scale.}
  \label{fig:case4-training}
\end{figure*}

The final case employs a single $2\times 2\times 2$ unit training configuration and parametrized load combination (Figure \ref{fig:case4-training}a), which mimics the FOMs clamped bottom face and prescribed vertical displacement on the top face. Snapshots are taken from all converged load steps. The resulting component ROM is evaluated in Section \ref{sec:results-case4} on cube shaped assemblies, increasing in size from $1\times 1\times 1$ unit to $19\times 19\times 19$ units, with cubes of size up to $6\times 6\times 6$ units evaluated directly against a FOM of equivalent size. In addition to the ROM of the displacement field, the gathered snapshots are used to train the EQP hyper-reduction operator \cite{chung2024navierstokes}, finding a sparse solution to the NNLS system with the Lawson-Hanson algorithm \cite{lawson1995nnls}.

\begin{table}[H]
  \centering
  \caption{Case 4, snapshot generation}
  \label{tab:training-case4}
  \tablefont
  \begin{tabular}{@{}ll@{}}
    \toprule
    Loading & Top displacement \\
    \midrule
    Domain & $2 \times 2 \times 2$ cells \\ \addlinespace
    Forcing function & \cell{$\mathbf{u} = (0, 0, -0.28\,t)$ on the top face\\
      $\mathbf{u} = \mathbf{0}$ on the bottom face\\ $t = 0.2, 0.4, \dots, 1$} \\ \addlinespace
    Number of parameters & 0 \\ \addlinespace
    Snapshots & 48 \\
    \bottomrule
  \end{tabular}
\end{table}

\section{Results}\label{sec:results}
This section presents the results of the numerical experiments introduced in Section \ref{sec:methods}. The main findings are summarized in Table \ref{tab:results-summary}. This table displays the speedup of the ROM relative to the FOM at 1\% relative displacement error $e =|\mathbf{u}_{\mathrm{ROM}} - \mathbf{u}_{\mathrm{FOM}}| / |\mathbf{u}_{\mathrm{FOM}}|$ (except for Case 4, whose error stays below 1\% at every basis size on the $6\times6\times6$ cube). The speedup is reported as the ratio of FOM to ROM solve wall time. As seen in the table, the speedup varies between 23.1-57.1 across the Cases 1-3, and reaches 291x for Case 4. This illustrates that a large speedup is achievable with the DGDD-ROM method at a high accuracy level. The following subsections demonstrate the case by case tradeoff between speed and accuracy, as well as showing the DGDD-ROM method's ability to generalize. The final subsection compares the scaling between cases. The numerical experiments were run on Apple M1 Max with 10 CPU cores and 64 GB of unified memory. 

\begin{table*}[tbp]
  \centering
  \caption{Summary of results. Basis size and speedup at 1\% relative error, interpolated linearly between the two sampled basis sizes on either side of 1\%. The error of Case 4 is below 1\% at every basis size, so Case 4 is reported at $R = 1$.}
  \label{tab:results-summary}
  \footnotesize
  \begin{tabularx}{\textwidth}{@{}lrLrr@{}}
    \toprule
    Case & $N$ & Basis sizes $R_r$ & $e$ [\%] & Speedup \\
    \midrule
    1         & $1.22 \times 10^{6}$ & Joint 10, Rods 6             & 1     & 23.1 \\
    2         & $7.63 \times 10^{6}$ & Joint 38, Beam 29, Column 29 & 1     & 57.1 \\
    3, cube   & $1.31 \times 10^{6}$ & 78                           & 1     & 41.8 \\
    3, beam 1 & $1.31 \times 10^{6}$ & 88                           & 1     & 50.3 \\
    3, beam 4 & $5.23 \times 10^{6}$ & 131                          & 1     & 25.2 \\
    4         & $4.42 \times 10^{6}$ & 1                            & 0.352 & 291  \\
    \bottomrule
  \end{tabularx}
\end{table*}

\subsection{Case 1: 2D lattice}\label{sec:results-case1}
\begin{figure*}[tbp]
  \centering
  \printfig{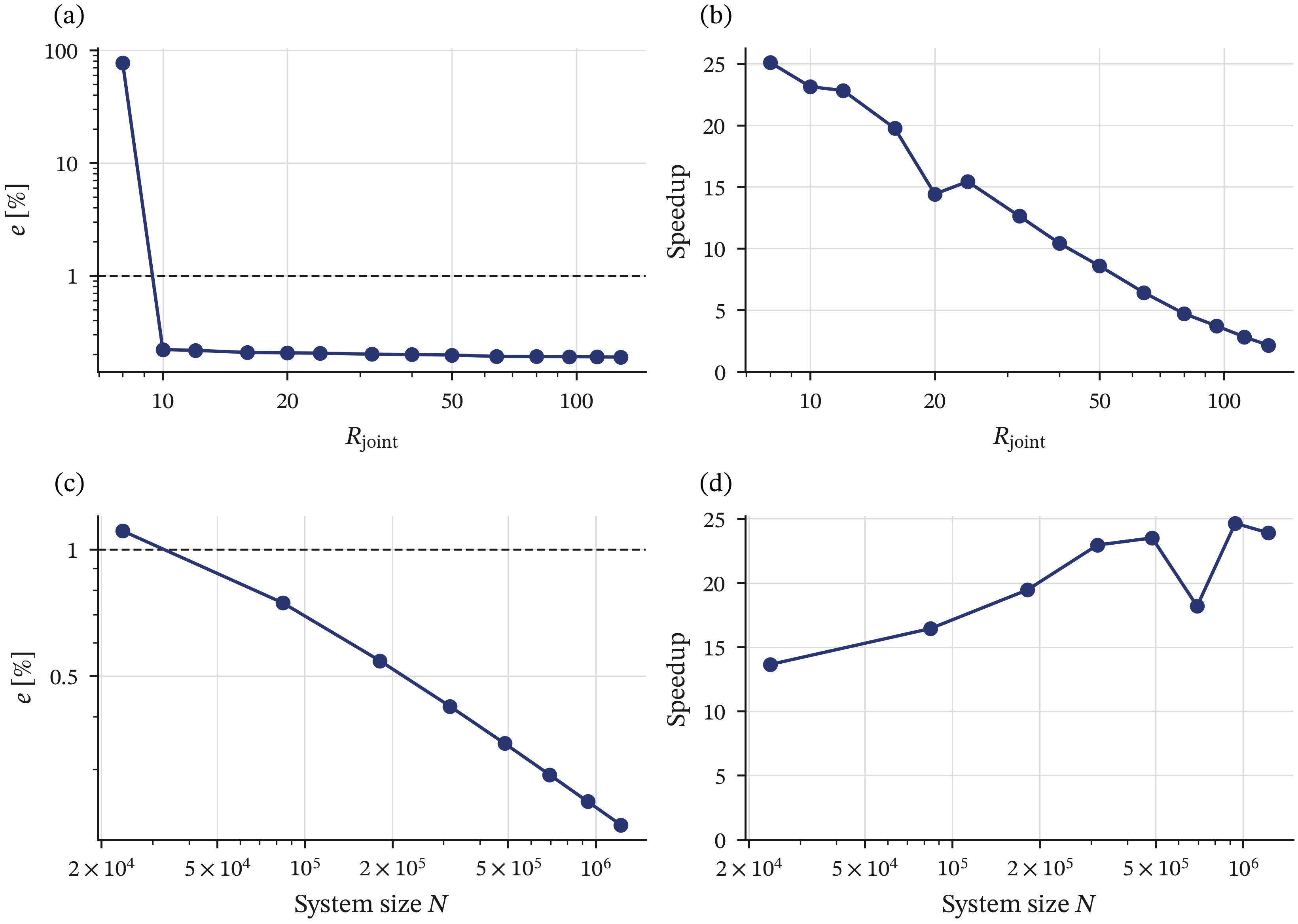}
  \caption{Case 1. (a) error and (b) speedup against the joint basis size $R_{\mathrm{joint}}$ on the $32 \times 32$ lattice, and (c) error and (d) speedup against the system size $N$ for lattices of $4 \times 4$ to $32 \times 32$ cells at $R_{\mathrm{joint}} = 10$. The rod basis size is 6 throughout. The system size grows by adding cells with the same mesh in every component. The dashed line marks 1\% error.}
  \label{fig:results-case1}
\end{figure*}

For Case 1, two scaling studies are conducted, both shown in Figure \ref{fig:results-case1}. In the first investigation (Figure \ref{fig:results-case1}a-b), the effect of the number of reference component basis vectors on ROM accuracy and speedup is investigated. The comparison FOM is the $32\times 32$ component displacement grid introduced in Section \ref{sec:methods-examples}. In Figure \ref{fig:results-case1}a, the number of basis vectors for the joint component is shown on the $x$-axis and the relative displacement error $e$ is shown on the $y$-axis. The number of basis vectors for the rod components is kept at 6 in both studies. The error drops from 77\% at 8 basis vectors to a plateau of approximately 0.2\% at 10 basis vectors and stays there as more basis vectors are added. The plateau follows from the training. Because the training problem is linear in its three parameters, the joint snapshots span only nine dimensions and the rod snapshots six, and all further singular values are at round-off level (Figure~\ref{fig:results-spectra}). Basis vectors beyond these carry no information from the training, and the remaining error of 0.2\% is the part of the lattice solution that lies outside the span of the training snapshots. In Figure \ref{fig:results-case1}b, the number of joint basis vectors is again shown on the $x$-axis, but in this case the speedup is plotted on the $y$-axis. The speedup falls steadily, from 23x at 10 basis vectors to 2.2x at 128 basis vectors. 
In the second investigation (Figure \ref{fig:results-case1}c-d), the number of joint basis vectors is fixed at 10 and the system size is increased by adding cells, from $4 \times 4$ to $32 \times 32$, with the same mesh in every component. 
As the number of degrees of freedom increases, the relative error decreases from 1.11\% to 0.221\%. A generally increasing speedup, between 13.6-24.6x, is noted with increasing number of degrees of freedom (Figure \ref{fig:results-case1}d).

\subsection{Case 2: 2D frame tower}\label{sec:results-case2}
\begin{figure*}[tbp]
  \centering
  \printfig{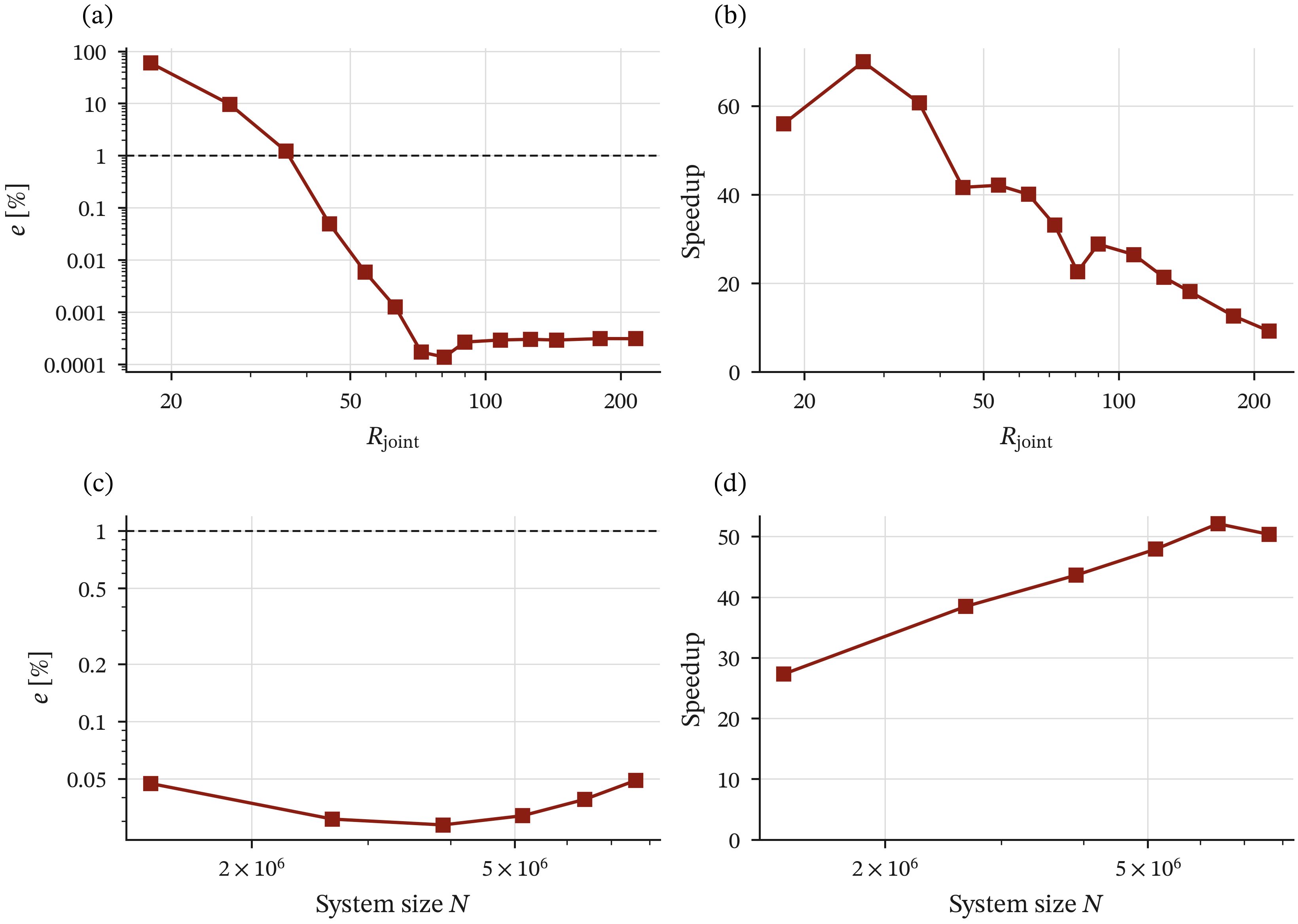}
  \caption{Case 2. (a) error and (b) speedup against the joint basis size $R_{\mathrm{joint}}$ on the 30-story tower, with $R_{\mathrm{beam}} = R_{\mathrm{column}} = 7R_{\mathrm{joint}}/9$, and (c) error and (d) speedup against the system size $N$ for towers of 5 to 30 stories at $(R_{\mathrm{joint}}, R_{\mathrm{beam}}, R_{\mathrm{column}}) = (45, 35, 35)$. The system size grows by adding stories with the same mesh in every component. The dashed line marks 1\% error.}
  \label{fig:results-case2}
\end{figure*}

The scaling studies for Case 2 are presented in Figure \ref{fig:results-case2}, in a similar manner to Case 1. For the basis scaling study (Figure \ref{fig:results-case2}a), the basis sizes of the joint, beam and column are scaled together as $(R_{\mathrm{joint}}, R_{\mathrm{beam}}, R_{\mathrm{column}}) = (9k, 7k, 7k)$. In this case the relative error drops sharply from 59\% relative error at 18 basis vectors, decreasing to 1.22\% at 36 vectors, and reaching a plateau at $2$--$3\times10^{-4}$\% at 72 bases, after which the error level stays flat. For the speedup study in Figure \ref{fig:results-case2}b, the speedup is initially 56x at 18 basis vectors, peaks at 70x at 27 vectors and declines to 9x at 216. Fixing the bases at $(R_{\mathrm{joint}},R_{\mathrm{beam}},R_{\mathrm{column}}) = (45,35,35)$, a scaling study of the FOM size is performed (Figure \ref{fig:results-case2}c-d), by incrementing the number of tower floors from 5 to 30. The relative error is in this case contained between 0.029-0.049\%, and the speedup increases with the number of FOM degrees of freedom from 27x to 50x.

\subsection{Case 2: building-code loading combinations}\label{sec:results-loadcases}
\begin{figure*}[tbp]
  \centering
  \printfig{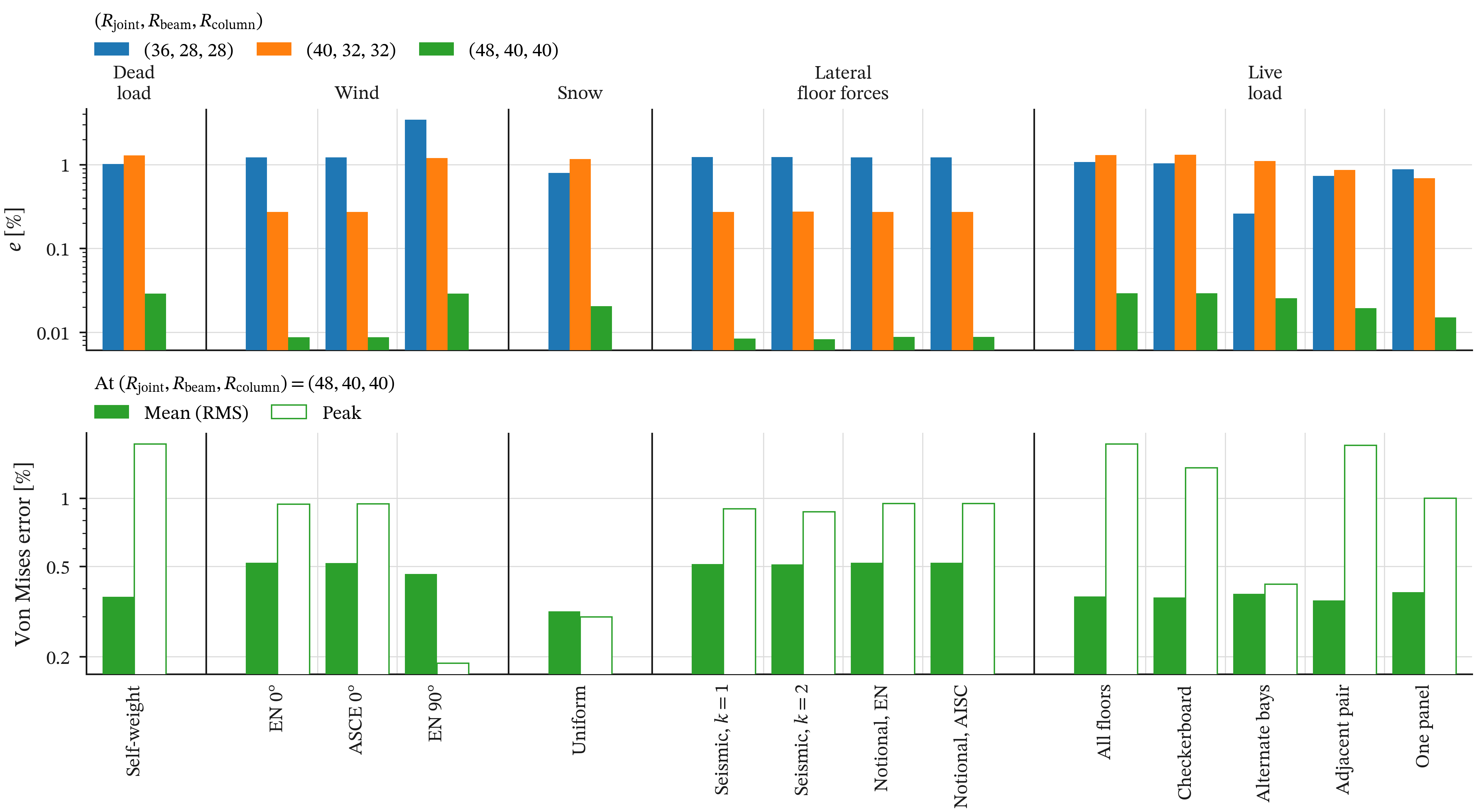}
  \caption{Case 2. Error on the 14 structural engineering loading combinations of Figure~\ref{fig:case2-loadcases}, with the ROM of Figure~\ref{fig:results-case2} and no retraining. Top: relative displacement error $e$ for three sets of basis sizes $(R_{\mathrm{joint}}, R_{\mathrm{beam}}, R_{\mathrm{column}})$. Bottom: mean (RMS) and peak relative von Mises stress error at $(48, 40, 40)$.}
  \label{fig:results-loadcases}
\end{figure*}

To evaluate the generalizability of the ROM, the same bases employed for the scaling study presented in Figure \ref{fig:results-case2} are subjected to the 14 engineering load combinations described in Section \ref{sec:design-loads}. No retraining is done: these loading combinations are not seen in the training data. The results are presented in Figure \ref{fig:results-loadcases}, where the top row shows the displacement error for three basis configurations. The error for the best performing basis combination $R_{\mathrm{joint}} = 48,\,R_{\mathrm{beam}} = 40,\,R_{\mathrm{column}} = 40$, are between 0.008-0.029\%. 
The bottom row of Figure \ref{fig:results-loadcases} shows the mean and peak von Mises stress error for this basis combination, it is noted that the peak von Mises error is at most 1.7\%, while averaged over the loading combinations, peak and mean von Mises error are 1.0\% and 0.4\% respectively.

\subsection{Case 3: 3D octet truss}\label{sec:results-case3}
\begin{figure*}[tbp]
  \centering
  \printfig{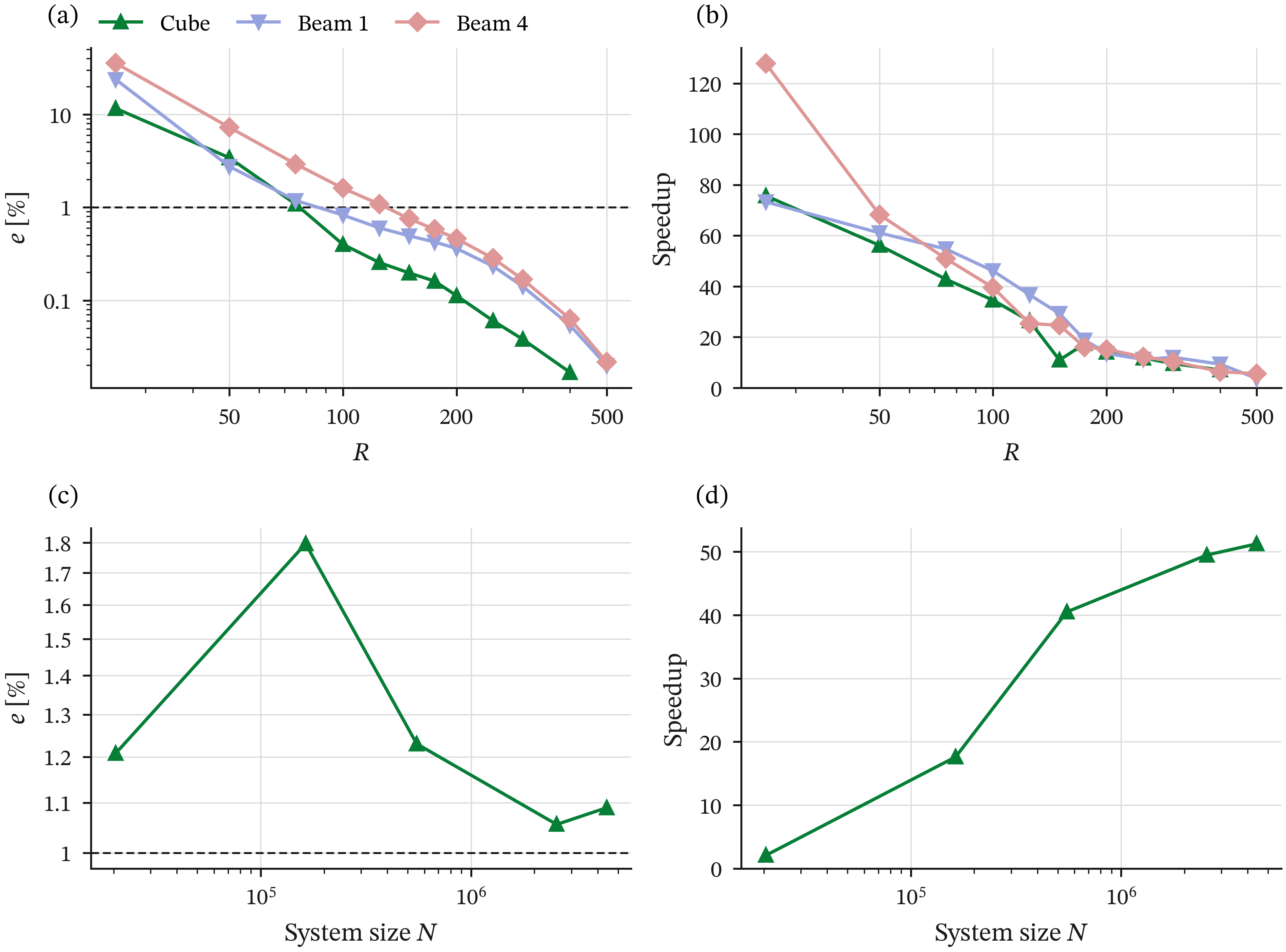}
  \caption{Case 3. (a) error and (b) speedup against the basis size $R$ on the cube and the two beams of Figure~\ref{fig:case3}, and (c) error and (d) speedup against the system size $N$ for cubes of 1, 2, 3, 5 and 6 cells per side at $R = 75$. Beam 1 is the slim beam and Beam 4 the thick beam. All problems use the same unit-cell basis. The system size grows by adding cells with the same mesh in every cell. The dashed line marks 1\% error.}
  \label{fig:results-case3}
\end{figure*}

For Case 3's scaling investigation, the same ROM basis is evaluated on the three types of target FOMs mentioned in Section \ref{sec:case3-setup}. The performance on each FOM as the number of basis vectors are incremented is presented in Figure \ref{fig:results-case3}a-b. The relative error decreases as the number of basis vectors increase, reaching 1\% relative error limit for the cube FOM at 78 basis vectors, for the thin beam FOM at 88 basis vectors and for the thick beam at 131 basis vectors.
For the cube and thin beam FOMs, the speedup falls from 76x and 73x at 25 basis vectors to 7x for the cube FOM at 400 vectors and 4x for the thin beam FOM at 500 vectors. For the thick beam FOM, the speedup decreases initially drastically from 128x at 25 basis vectors to 68x at 50 vectors, subsequently following the same trends as the cube and thin beam FOM. A FOM size scaling investigation for the cube FOM is presented in Figure \ref{fig:results-case3}c-d. Here the number of basis vectors is fixed at 75 vectors and the number of unit cells in each dimension of the FOM was varied between 1-6. The relative error is kept between 1.06-1.80\% and the speedup runs between 2.1-51.3x.

\subsection{Case 4: hyperelastic octet truss cube}\label{sec:results-case4}
\begin{figure*}[tbp]
  \centering
  \printfig{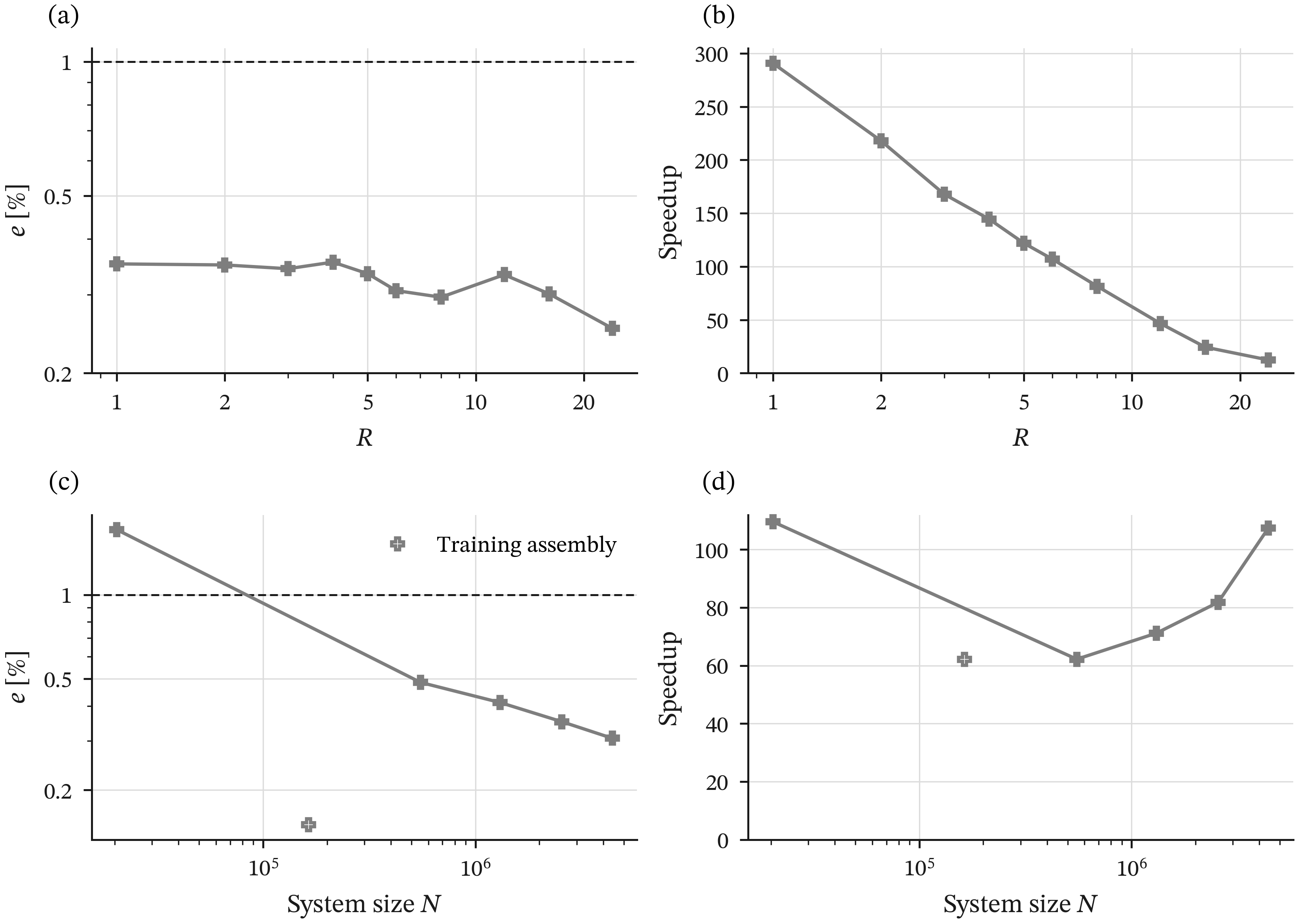}
\caption{Case 4. (a) error and (b) speedup against the basis size $R$ on the $6 \times 6 \times 6$ cube, and (c) error and (d) speedup against the system size $N$ for cubes of 1 to 6 cells per side at $R = 6$. The open marker is the $2 \times 2 \times 2$ training assembly. The dashed line marks 1\% error.}
  \label{fig:results-case4}
\end{figure*}

A similar scaling investigation as the previous three examples is undertaken for the hyperelastic octet truss. For this case the basis vector was trained on $2\times 2 \times 2$ unit FOM and the evaluation is undertaken on a 1-6 unit FOM for the same loading as described in Section \ref{sec:case4-setup}. The prescribed displacement BC is well captured by one basis vector, as is shown by the stagnant relative error of approximately 0.3\% in Figure \ref{fig:results-case4}a, which leads to a large speedup of 290x (Figure \ref{fig:results-case4}b). The effect of the system size on the error is shown in Figure~\ref{fig:results-case4}c. On the cubes that are not part of the training, the error decreases from 1.7\% at $N=2\times10^4$ to 0.49\% at $N=5.5\times10^5$ and 0.31\% at $N=4.4\times10^6$. The training assembly itself, at $N=1.6\times10^5$, has a lower error of 0.15\% and is shown with an open marker. Figure~\ref{fig:results-case4}d shows the speedup, which drops from 110x at $N=2\times10^4$ to 62x at $N=5.5\times10^5$ and then grows to 107x at $N=4.4\times10^6$. The reason for the non-monotonic growth is due to inconsistency in the number of Newton iterations needed for convergence between the ROM and FOM. 

\subsection{Scaling across cases}\label{sec:results-scaling}
\begin{figure*}[tbp]
  \centering
  \printfig{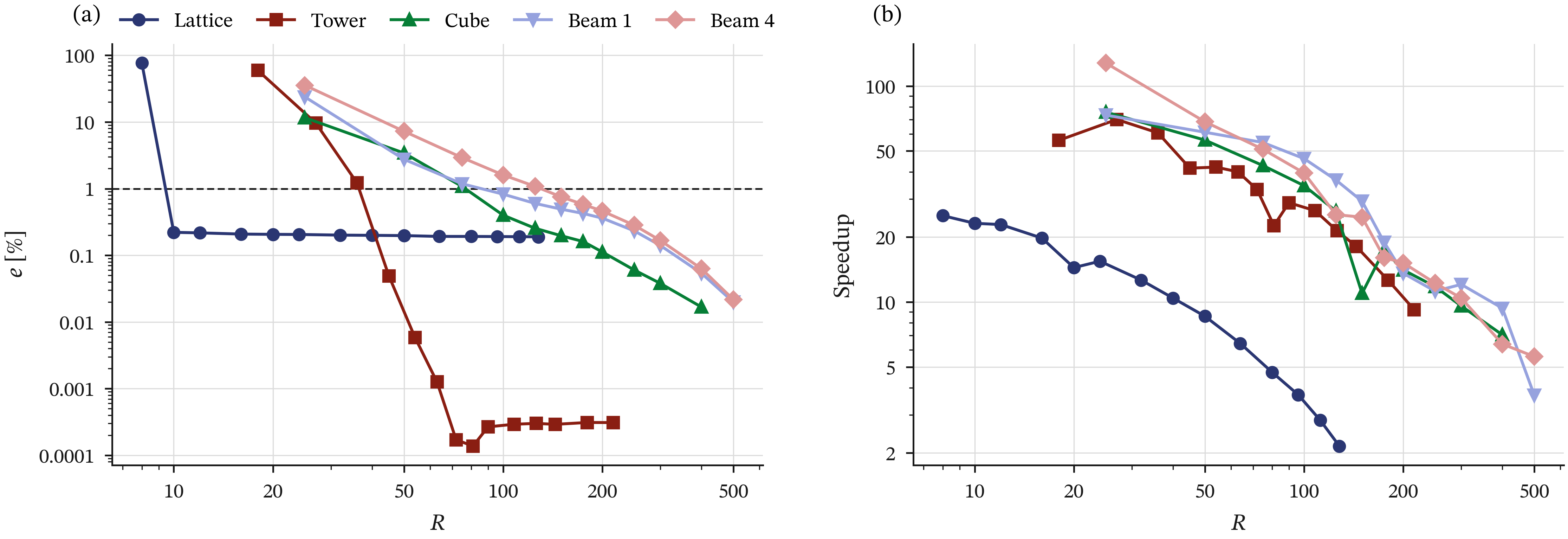}
  \caption{Cases 1 to 3. (a) error and (b) speedup against the basis size on the fixed problems of Figures~\ref{fig:results-case1}--\ref{fig:results-case3}, the $32 \times 32$ lattice, the 30-story tower, the cube and the two beams. For the lattice and the tower, $R$ is the joint basis size. The dashed line marks 1\% error.}
  \label{fig:results-basis}
\end{figure*}

\begin{figure*}[tbp]
  \centering
  \printfig{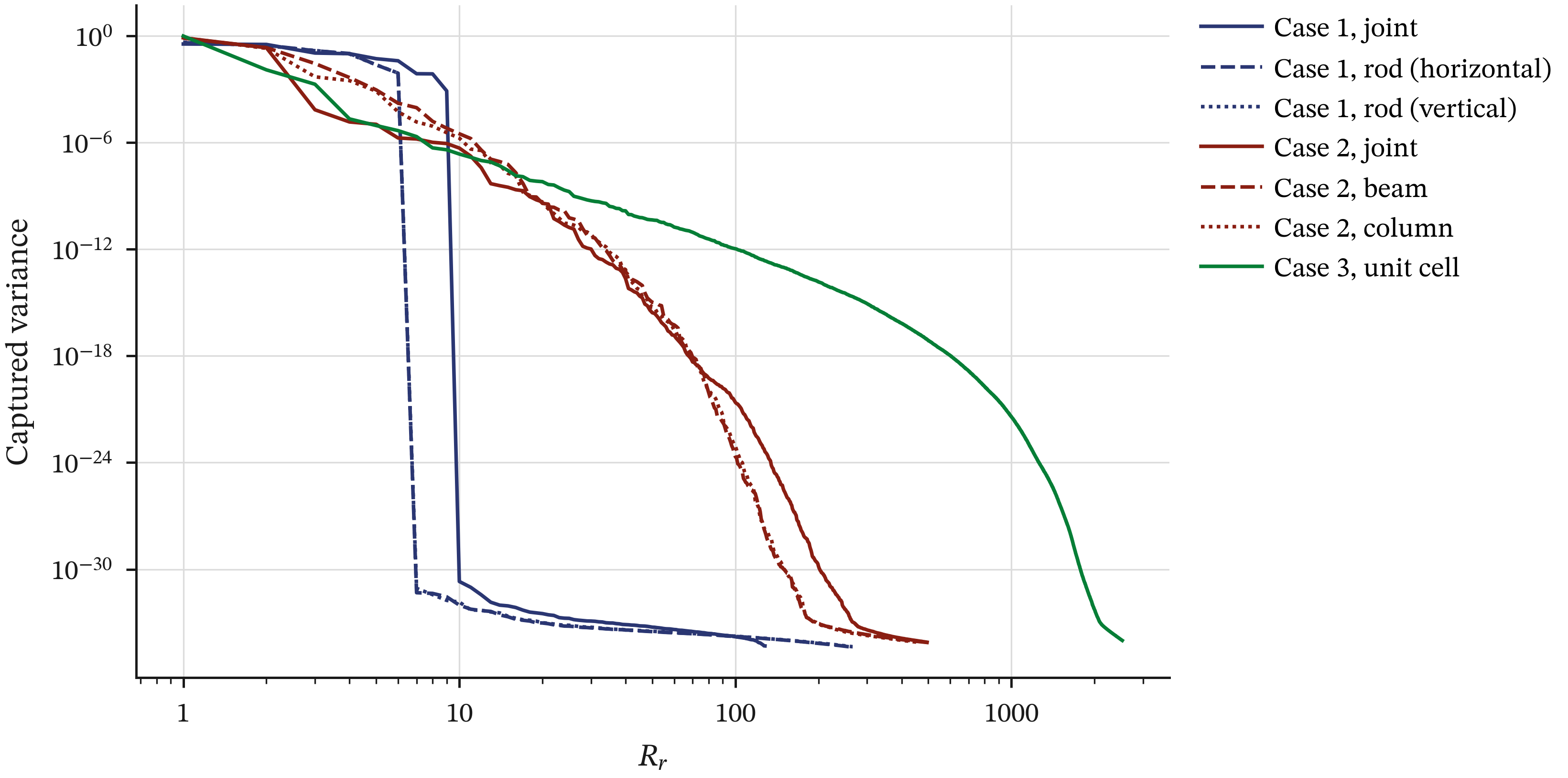}
  \caption{Cases 1 to 3. Fraction of the snapshot variance captured by each mode of the reference component bases, ${}_{R_r}s_r^2 / \sum_j {}_{j}s_r^2$, against the mode number $R_r$. The Case 1 joint and rod bases have 9 and 6 modes above round-off.}
  \label{fig:results-spectra}
\end{figure*}

The scaling across Cases 1-3 are superimposed in Figure \ref{fig:results-basis}a-b. Case 4 is omitted due to the flat error shown in Section \ref{sec:results-case4}. The speedup and relative error are inversely correlated, necessitating finding a tradeoff between speed and accuracy. The decay of the singular value spectrum (Figure \ref{fig:results-spectra}) may provide an explanation for the different relationships between relative error and basis size among cases. Seen in the figure is the basis size on the $x$-axis and the captured variance fraction on the $y$-axis. The component bases for Case 1 decay abruptly and then plateaus, similarly to the error for Case 1 shown in Figure \ref{fig:results-basis}a. Similarly, comparing Figure \ref{fig:results-basis}a and Figure \ref{fig:results-spectra} correlates the faster decay of captured variance in Case 2 with its faster error reduction compared to Case 3. 

\section{Discussion and conclusion}\label{sec:discussion-conclusion}
This work extends the DGDD-ROM framework for acceleration of finite element simulations to elasticity problems. The extension applies to both linear elastic and neo-Hookean hyperelastic materials. Additionally, this work represents the first time that DGDD-ROM has been extended to a three dimensional formulation. To demonstrate the effectiveness of the method, four numerical example cases with increasing complexity are benchmarked, by training a component-based ROM on small high fidelity assembly snapshots and comparing to a large FOM that was not observed during training. The numerical results demonstrate that in each of the four cases, speedups of 23-57x are attainable at 1\% relative displacement error in Cases 1–3, and 291x in Case 4. The speedup is correlated with the complexity of the components and the decay of the singular value spectra for the component bases, along with the relative size of comparison FOM to ROM. Additionally, the trained ROM basis for the second case was shown to generalize to a range of commonly employed loading combinations for building design, maintaining the accuracy shown on the benchmark FOM while enabling a high speedup. Such a capability is vital for the fast verification of potential designs of mechanical systems. In three dimensions the ROM basis was shown to generalize over different typologies: one and the same basis proved both fast and accurate when assembled into a cube under compressive loading as well as when assembled to midpoint loaded simply supported beams of varying thickness. 

In this study, the components are assumed to have conforming ports, and to be translated copies of one another. A further extension into non-conforming ports and rigid motion invariance could further increase the efficiency of the ROM basis by reducing the number of training runs. For example, the horizontal rod component in case 1 could be the same type as the vertical rod component. The DG formulation employed in this study for hyperelasticity is IIPG and therefore its tangent stiffness matrix is unsymmetric. This rules out symmetric solvers such as Cholesky factorization or the conjugate gradient method, which raises the cost of each Newton iteration. Further work on the hyperelastic DGDD-ROM formulation can aim to improve the positive definiteness of the tangent stiffness matrix. The DGDD-ROM method allows for cheap training performed on snapshots of small component assemblies. In the online mode, the ROM solves assemblies significantly larger than its training, orders of magnitude faster than the equivalent FOM, while maintaining a relative displacement error of less than 1\%. The generalization over topologies and boundary conditions show the potential to significantly accelerate structural finite element simulations using sparse training data. This enables engineers to train a library of reduced components and optimize the system built from them. The hyperelastic extension opens the method to simulation and design of architected metamaterials under large deformation, whose mechanical response depends on the arrangement of individual cells.

\section*{Acknowledgments}
Axel Larsson was supported by the U.S. National Science Foundation under Grant No. 2122269 and by an internal seed grant from the Princeton University Laboratory for Artificial Intelligence (AI Lab), award No. 2025-42.
Part of this work was performed while Axel Larsson was a research intern at Lawrence Livermore National Laboratory (LLNL), supported by the Mathematical Sciences Graduate Internship (MSGI) program administered by the U.S. National Science Foundation. Youngsoo Choi was supported by the U.S. Department of Energy, Office of Science, Advanced Scientific Computing Research program, through the Scientific Discovery through Advanced Computing (SciDAC) Institute ``LEADS: LEarning-Accelerated Domain Science'' under Project No.~SCW1933. Lawrence Livermore National Laboratory is operated by Lawrence Livermore National Security, LLC, for the U.S. Department of Energy, National Nuclear Security Administration, under Contract DE-AC52-07NA27344. IM release number: LLNL-JRNL-2027738.

\section*{Code availability}
The methods are implemented in the open-source library scaleupROM (\url{https://github.com/LLNL/scaleupROM}). The input files and scripts that reproduce all results in this paper are available at \url{https://github.com/LLNL/scaleupROM/tree/al/paper-workflow/examples/linelast/paper}.

\bibliographystyle{IEEEtran}
\bibliography{references}
\end{document}